\documentclass[a4paper,12pt, fullpage, reqno]{article}
\usepackage{color,soul}
\usepackage[scr=boondoxo,scrscaled=1.05]{mathalfa}
\usepackage[hidelinks]{hyperref}
\usepackage[title]{appendix}
\usepackage{amssymb} 
\usepackage{graphicx}
\usepackage{amsmath}
\usepackage{theorem}
\usepackage{arydshln}
\usepackage{enumitem}
\usepackage{scalerel}
\usepackage{bm}
\usepackage{mathtools}
\usepackage{nicefrac}
\usepackage{dashbox}
\usepackage{url}
\usepackage[normalem]{ulem}

\providecommand{\qed}{\hfill\ensuremath{\Box}}

\newtheorem{theorem}{Theorem}
\newtheorem{corollary}{Corollary}
\newtheorem{definition}{Definition}
\newtheorem{lemma}{Lemma}
\newtheorem{proposition}{Proposition}

\newtheorem{theoremC}{Theorem}

\theorembodyfont{\upshape}
\newcommand{\envend}{{\unskip\nobreak\hfil\penalty50\hskip1em\null\nobreak\hfil$\Diamond$%
  \parfillskip=0pt\finalhyphendemerits=0\par}}
\newtheorem{remarkx}{Remark}
\newenvironment{remark}{\begin{remarkx}}{\envend\end{remarkx}}
\newtheorem{examplex}{Example}
\newenvironment{example}{\begin{examplex}}{\envend\end{examplex}}

\usepackage{tikz}
\usetikzlibrary{positioning,decorations.pathreplacing,arrows.meta}

\usepackage{wasysym, microtype, natbib}
\usepackage{tikzsymbols}
\usepackage{mdframed}
\usepackage{subfig}
\usepackage{stackengine}

\usepackage{float}

\newenvironment{proof}{\paragraph*{Proof.}}{\qed}
\newcommand{\proofstep}[1]{\par\medskip\noindent\textnormal{\textbf{#1}}\enspace\ignorespaces}

\newcommand{\RR}{\mathbb{R}}

\newcommand{\ignore}[1]{}

\newcommand{\bea}{\begin{eqnarray}}
\newcommand{\eea}{\end{eqnarray}}
\newcommand{\beaa}{\begin{eqnarray*}}
\newcommand{\eeaa}{\end{eqnarray*}}

\newcommand{\DD}{\mathcal{D}}
\newcommand{\XX}{\mathcal{X}}

\begin{document}

	\title{Matching with Attributes% 
\thanks{We thank Ahmet Alkan, Nick Arnosti, Georgy Artemov, Ivan Balbuzanov, Gilat Levy, Rocco Macchiavello, Alex Nichifor, Antonio Nicol\`o, Santanu Roy, Hamid Sabourian, Larry Samuelson, Eduard Talam\`as, Alex Teytelboym, Leeat Yariv, Kemal Yildiz, and the reviewers and the audience at EC'26 and MATCH-UP 2026 for valuable comments. Erdil gratefully acknowledges the ERS grant from the University of Melbourne and the support of the Keynes Fund at Cambridge.}}
	
\author{Battal Do\u{g}an%
\footnote{University of Bristol. \texttt{battal.dogan@bristol.ac.uk}}
\and 
Aytek Erdil%
\footnote{University of Cambridge. \texttt{nae25@cam.ac.uk}}
}
	
	\date{December 23, 2026}
	
	\maketitle
	
	\begin{abstract}

    When firms hire multiple workers under contractual terms such as wages, hours, or tasks, complementarities can preclude stable outcomes. Yet stability is guaranteed in many markets where firms do not view all contracts as substitutes. Which preferences, then, guarantee stability? We propose a new framework building on a common feature in practice: firms evaluate workers by their attributes rather than their names, and their preferences apply coherently across populations. We formalize this coherence as \textit{density}, a property easily verified in applications. Under density, weak substitutes, which requires substitutability only over menus involving distinct workers, is sufficient and, in a maximal-domain sense, necessary for stability. In the standard fixed-population model, by contrast, no weakening of substitutes restricted to such menus guarantees stability. Adding weak size monotonicity yields a corresponding maximal-domain characterization for the existence of stable and strategy-proof mechanisms. Deferred acceptance is then the unique such mechanism and is group strategy-proof.

	\end{abstract}

\medskip
{\small
\par}

\newpage

%%%%%%%%%%%%%%%%%%%% INTRODUCTION %%%%%%%%%%%%%%%%%%%%

\section{Introduction}

Understanding which preferences guarantee the existence of equilibrium is central to economic theory, from convexity in general equilibrium \citep{arrow_debreu_1954,mckenzie1954} to gross substitutes in economies with indivisible goods \citep{kelso82,gul99}. In matching markets, the relevant notion of equilibrium is \emph{stability}: no group of agents can profitably deviate by rematching among themselves. Stability has played a key role in market design, with broad real-world impact, guiding the organization of various entry-level labor markets and the design of centralized clearinghouses for schools, colleges, and public agencies, where it also captures fairness and distributional objectives.%
\footnote{See, e.g., \citet{roth1991natural,roth2002economist} for stability's role in the long-term viability of matching mechanisms, and \citet{balson99} and \citet{abdulson03} for fairness considerations. For a broader discussion of the practical impact of market design, see \citet{KominersTeytelboymCrawford2017} and \citet{Sonmez2025}.}

In practice, matches often involve contractual terms, such as wages, working hours, or tasks, and firms' preferences over sets of contracts may exhibit complementarities. As a result, stable outcomes need not exist. Yet in many matching markets, stable outcomes are guaranteed to exist even though firms' preferences exhibit complementarities among contracts and hence violate \emph{substitutes}, the classical sufficient condition for stability \citep{hatfi04}.\footnote{Examples include medical residency matching with regional caps in Japan \citep{kamada_kojima_aer}, military branch assignments in the US Army \citep{sonmez13,sonmez13b}, the allocation of airline seat upgrades \citep{kominers_sonmez}, the placement of legal and teaching trainees in Germany \citep{dimakopoulos_heller_2019,hidden}, admissions to master's programs in psychology in Israel \citep{israeli}, affirmative action at India's Institutes of Technology \citep{aygun19,aygun22}, and interdistrict school choice \citep{hky2019}.} These applications have motivated a substantial literature seeking weaker sufficient conditions for stability, which have in turn informed practical market design.\footnote{See, for example, \citet{hatkoj10,hidden,hatfield_et_al_2021} for weaker sufficient conditions and \citet{greenberg_army} for the recent redesign of the US Army's cadet assignment system informed by these theoretical developments.} Despite this progress, our understanding of which features of preferences enable stable design remains incomplete.\footnote{In particular, characterizing a largest domain of firms' preferences that guarantees the existence of stable outcomes has remained an open question; see \citet{hatfield_et_al_survey} for a discussion of this question.}

We revisit this question by developing a new framework motivated by how preferences arise in practice. Firms evaluate workers based on their skills and experience, while schools and colleges evaluate applicants based on their qualifications, eligibility, and priorities. In centralized matching markets, preferences of schools, hospitals, and public agencies typically reflect general allocation principles specified before the identities and number of applicants are known. In all these settings, preferences depend on individuals' attributes rather than their names, and the role a worker plays in a firm's preferences is typically not unique to that worker: another conceivable worker with sufficiently similar attributes could play the same role. Thus, preferences apply coherently across conceivable populations of different sizes and compositions.

We formalize this perspective by recasting the standard model of \citet{hatfi04}. Rather than starting with a fixed population of workers, we start with an infinite type space, with each type recording the attributes relevant to firms' preferences. Different finite populations of workers can be drawn from this space. In each population, workers and firms face a standard matching problem in which matches specify contractual terms. The key difference is that firms' preferences are defined not only for a fixed finite population, but for a rich family of conceivable populations drawn from the underlying type space of workers.

We capture coherence of preferences by a property we call \emph{density}: given any population and any worker $w$, we can add another type $w'$ that is \emph{similar} to $w$ in the sense that replacing $w$ with $w'$ preserves all of the firm's preference comparisons between the feasible sets of contracts. To illustrate density in terms of choice behavior, consider a college that admits applicants in order of academic qualifications up to its capacity. Given any applicant population that includes Ann, imagine an additional applicant, Annie, who ranks immediately above or below Ann. Replacing Ann with Annie in any subset of the original population would leave the college's admission choices from that subset unchanged, except that Annie would be admitted in place of Ann whenever Ann would have been admitted.

Density holds for a broad class of preferences encountered in applications. In particular, preferences are dense when they depend only on applicants' categorical attributes (e.g., membership in protected categories), their relative positions in priority rankings, and contractual terms (Proposition~\ref{prop:rank-based-density}). An applicant is similar to another if they have the same categorical attributes and the same position relative to other applicants in each priority ranking. Density can also arise when firms' preferences are continuous in workers' quantitative attributes, such as productivity or skills, as is standard in labor market sorting models \citep[e.g.,][]{becker73,eeckhout_kircher_2018,lindenlaub_2017}.

We show that, under density, the question of which preferences guarantee stability admits a surprisingly simple answer: \emph{weak substitutes} is sufficient for the existence of stable outcomes (Theorem~\ref{thm:characterization_stable_richness}). Weak substitutes requires that, given any menu containing at most one contract per worker, which we call a \emph{feasible menu}, a contract chosen by a firm remains chosen when other contracts are removed \citep{hatfield2008matching}. The classical \emph{substitutes} condition \citep{hatfi04} imposes the same requirement on all menus, including those containing multiple contracts from the same worker. We also show that the maximal-domain necessity result of \citet{hatfield2008matching} extends to our framework: if one firm's preferences violate weak substitutes, there are dense, unit-demand preferences of other firms and preferences of workers for which no stable outcome exists (Theorem~\ref{thm:necessity_stability}). Thus, under density, weak substitutes characterizes the maximal domain of preferences that contains all unit-demand preferences and guarantees the existence of stable outcomes.

In contrast, weak substitutes is not sufficient to guarantee the existence of a stable outcome in the fixed-population model \citep{hatfield2008matching}. Importantly, density alone does not rule out any preference relation in the fixed-population model: every such relation admits a dense extension on a suitable type space (Proposition~\ref{prop:extension}). The difference arises because density links preferences across populations, allowing weak substitutes in larger populations to constrain choices in a given population.

To see how this works, consider a firm that seeks to utilize as much as possible of a budget of 48 staff-hours by hiring workers part-time for 16 hours or full-time for 40 hours. These preferences exhibit a complementarity among part-time contracts: from a feasible menu containing three part-time contracts and one full-time contract, the firm chooses all three part-time contracts, but if one of the part-time contracts is removed, it chooses the full-time contract instead. In a population of three workers, however, this complementarity manifests itself only on infeasible menus, since a menu containing four contracts necessarily involves multiple contracts with the same worker. Thus, the firm's preferences satisfy weak substitutes within this population. With a fourth worker, the same complementarity manifests itself on feasible menus and violates weak substitutes. The three-worker case is essentially the counterexample of \citet{hatfield2008matching}, who show that weak substitutes is insufficient for stability in the fixed-population model. Our attribute-based interpretation of their counterexample (discussed in more detail in Example~\ref{ex:staffing}) reveals why it does not extend to our framework: complementarities that manifest themselves only on infeasible menus in one population can be detected by weak substitutes in larger populations.

More generally, by assigning contracts involving the same worker to distinct, similar workers, we can transform an infeasible menu into a feasible menu in a larger population. The resulting menu, however, offers the firm additional possibilities, since it can now select multiple contracts that originally involved the same worker. Consequently, choices from the two menus need not mirror one another. Nevertheless, we show that density provides enough discipline to establish that weak substitutes implies \emph{observable substitutes} \citep{hatfield_et_al_2021}, a condition known to guarantee stability.

Our result provides an important insight into stable design: under density, understanding how firms choose among contracts with distinct workers is enough both to verify that stable outcomes are guaranteed and to explain why existing designs achieve them. This insight could not have emerged within the fixed-population model: as we show, any weakening of substitutes that guarantees stable outcomes in that model must restrict choices from infeasible menus (Proposition~\ref{prop:feasible-menus}).

We obtain a similarly simple characterization of preferences that guarantee the existence of a stable and strategy-proof mechanism. Under density, weak substitutes together with \emph{weak size monotonicity}, which requires firms to choose no fewer contracts from larger feasible menus, is sufficient and, in a maximal-domain sense, necessary for the existence of such a mechanism (Theorems~\ref{thm:characterization_stable_strategy_proof_richness} and~\ref{thm:necessity_stable_strategy_proof}). In the fixed-population model, \citet{hatfield_et_al_2021} characterize the existence of such a mechanism through three conditions: \textit{observable substitutes}, \textit{observable size monotonicity}, and \textit{non-manipulability via contractual terms}. Moreover, the first two conditions restrict choices from infeasible menus, while the third concerns incentives to manipulate contractual terms. Under density, all three are replaced by two conditions on choices from feasible menus alone.

Under density and weak substitutes, the deferred acceptance mechanism \citep{gale62} coincides with the cumulative offer mechanism \citep{hatfi04} and always produces a stable outcome. When weak size monotonicity also holds, it is the unique stable and strategy-proof mechanism and is group strategy-proof. This stronger incentive guarantee is not generally implied by the conditions characterizing stable and strategy-proof mechanisms in the fixed-population model \citep{hatfield_et_al_2021,Kasuya2021}. Our results thus provide a theoretical foundation for the widespread use of DA-style procedures in applications.\footnote{These conclusions hold even though the set of stable outcomes need not form a lattice, contain a worker-optimal outcome, or satisfy the rural hospitals theorem (Appendix~\ref{app:structure}).}

Our results also simplify the task of establishing stability and incentive properties in applications. Since many applications call for mechanisms that work for populations of different sizes and compositions, existing studies already verify sufficient conditions across populations. Once density is verified, which is typically straightforward, it suffices to check weak substitutes and weak size monotonicity, without examining choices from infeasible menus (see Section~\ref{sec:verification} for a concrete illustration). More broadly, our results help explain which features of institutional preferences have made stable and strategy-proof design possible across a wide range of applications. Our main results also extend to settings in which firms' choice rules, rather than their preferences, are the primitives, provided that these rules satisfy irrelevance of rejected contracts \citep{aygson2013} (Appendix~\ref{app:choice}).

Finally, our framework  provides a unified perspective on several prominent conditions for stability developed in the fixed-population model. Under density, weak substitutes \citep{hatfield2008matching}, observable substitutes \citep{hatfield_et_al_2021}, and substitutable completability \citep{hidden} are equivalent (Corollary~\ref{cor:equivalences}).%
\footnote{Even under density, weak substitutes need not imply bilateral substitutes \citep{hatkoj10}, and hence need not imply substitutes (Appendix~\ref{sec:bilateral_example}).} 
Moreover, a firm's preferences over a fixed population admit a substitutable completion if and only if they can be extended to dense preferences satisfying weak substitutes (Proposition~\ref{prop:completion_representation}). Thus, substitutable completability captures precisely what density and weak substitutes jointly imply for preferences within a fixed population.

%%%%%%%
%%%%%%% RELATED LITERATURE
%%%%%%%
\subsubsection*{Related literature}

Following \citet{hatfi04}, several sufficient conditions for stability weaker than substitutes have been identified, including bilateral and unilateral substitutes \citep{hatkoj10}, observable substitutes \citep{hatfield_et_al_2021}, and substitutable completability \citep{hidden}.\footnote{\citet{flanagan2014} identifies further sufficient conditions as well as a necessary condition stronger than weak substitutes.} \citet{hatfield_et_al_2021} provide the first maximal-domain characterization of the existence of stable and strategy-proof mechanisms and show that any such mechanism coincides with the cumulative offer mechanism. \citet{schlegel2020} shows that their ``non-manipulability via contractual terms'' condition is redundant when workers' preferences are monotone in contractual terms. Our characterization requires no such restriction on workers' preferences.

\citet{hirata-kasuya-2017} show that there is at most one stable and strategy-proof mechanism whenever firms' choice rules satisfy irrelevance of rejected contracts, but they do not characterize when such a mechanism exists nor identify it in general. The cumulative offer mechanism is group strategy-proof under substitutes and size monotonicity \citep{hatkoj09} and under the conditions of \citet{schlegel2020}, but as \citet{Kasuya2021} shows, not necessarily under those of \citet{hatfield_et_al_2021}. \citet{ravi_isomorphism} shows that deferred acceptance is group strategy-proof when choice rules satisfy a condition called ``DA-strategy-proofness,'' which does not by itself guarantee stability. Under density, weak substitutes and weak size monotonicity guarantee stability and imply DA-strategy-proofness, hence group strategy-proofness.

\citet{hidden} establish stability through a substitutable completion defined on an auxiliary many-to-many domain. In applications, such completions are often constructed from the same attributes that govern firms' choices \citep{dimakopoulos_heller_2019,israeli,aygun22,hky2019,dogan_erdil_2025}. Our attribute-based framework provides a foundation for this approach: under density, we construct the completion directly from the firm's preferences over other possible populations, by replacing workers with similar types. Related embeddings of matching with contracts into models with salaries appear in \citet{echenique2012}, \citet{schlegel_embedding}, and \citet{ravi_isomorphism}.

More broadly, our paper contributes to the study of preference domains that guarantee equilibrium in economies with indivisibilities. \citet{gul99} show that gross substitutes is the maximal domain containing unit-demand preferences for which Walrasian equilibrium is guaranteed (see also \citealp{yang2017}), and \citet{hatkom2017} characterize substitutability as the maximal domain for many-to-many matching with contracts. Other approaches study equilibrium existence through alternative forms of substitutability and complementarity \citep{sun_yang,baldwin_klemperer2019,rostek_2020,baldwin_et_al_2023,jagadeesan_teytelboym_2026}. Our attribute-based modeling framework yields a simple characterization of the preferences that guarantee equilibrium in many-to-one matching with contracts.

Variable-population models have a long tradition in the axiomatic literature on resource allocation (see \citealp{Thomson2011} for a survey) and have been employed to study properties and characterizations of deferred acceptance mechanisms (e.g., \citealp{klausklijn2013,ehlersklaus2016}). Our notion of density, by capturing a natural form of coherence in preferences across populations, simplifies the characterization of preferences that guarantee stability.

A separate strand of the literature establishes the existence of stable outcomes in markets with a continuum of agents, allowing for complementarities or peer preferences \citep{AzevedoHatfield2018,Leshno2022,che_et_al_2019,Cox_2025}. In our framework, by contrast, richness concerns the space of potential workers, not the size of the realized market: every problem remains a finite problem as in \citet{hatfi04}.

The rest of the paper is organized as follows. Section~\ref{model} introduces the model. Section~\ref{sec:dense} defines dense preferences and dense choice rules and discusses density in applications. Section~\ref{main_results} presents our main results, Section~\ref{sec:toolkit} discusses connections to existing conditions and implications for institutional design, and Section~\ref{sec:conclusion} concludes. Proofs are in Appendix~\ref{app:proofs}. Appendix~\ref{app:choice} extends our results to choice rules as primitives. Appendix~\ref{appendix:remarks} revisits several examples from the literature.

%%%%%%%%%%%%%%%%%%%%%
%%%%%%%%%%%%%%%%%%%% MODEL 
%%%%%%%%%%%%%%%%%%%%
\section{Model}
\label{model}

\subsection{Framework}

A matching-with-contracts problem features a finite set of hospitals, a finite set of doctors, and a finite set of contractual terms.\footnote{Following the literature initiated by \cite{hatfi04}, we will adopt the terminology of {\em hospitals} and {\em doctors}, and make notational choices accordingly.} Key to our study is the perspective that in hospitals' preferences, what matters about a doctor is her attributes, not her name. A doctor's {\em type} captures all the attributes relevant for hospitals' preferences. Therefore, we fix a finite set $H$ of {\bf hospitals}, an infinite \textbf{type space} $\Theta$ for doctors, and a finite set $T$ of {\bf contractual terms}.

In any given problem, there is a finite set of doctors with distinct types. Hence we identify each doctor with her type, and use the terms `doctor' and `type' interchangeably. We fix a collection $\DD$ of finite subsets of $\Theta$, the \textbf{admissible populations}, which are the sets of doctors that may be present in a problem. We assume that every subset of an admissible population is admissible.

A {\bf contract} is a triple $(d, h, t) \in \Theta \times H \times T$.  We denote by $\mathsf{d}(x)$ and $\mathsf{h}(x)$, respectively, the doctor and the hospital associated with contract $x$, so if $x = (d, h, t)$, then $\mathsf{d}(x) = d$ and $\mathsf{h}(x) = h$. Given a set of contracts $Y\subseteq \Theta \times H \times T$, we denote by $Y_d$ and $Y_h$ the sets of contracts in $Y$ associated with $d$ and $h$, respectively, and we denote by $\mathsf{d}(Y)$ the set of doctors associated with some contract in $Y$. We call $Y$ \textbf{feasible} if no doctor is associated with multiple contracts in $Y$.

Given any $D \in \DD$, we denote the set of contracts involving doctors from $D$ by $X^D = D \times H \times T$, those involving $h$ by $X_h^D= D \times \{h\} \times T$, and the feasible sets of contracts involving doctors from $D$ together with $h$ by $\XX_h^D=\{ Y \ | \ Y \text{ is feasible and } Y \subseteq X_h^D \}$.

We denote by $\XX_h$ the set of all feasible sets of contracts associated with $h$, i.e., 
\[
\XX_h \ \ = \ \ \bigcup_{D \in \DD} \XX_h^D
\ \ = \ \ \{ Y \ | \ Y \in \XX_h^D \text{ for some } D \in \DD\}.
\]

Each hospital $h$ has a \textbf{preference relation} $\succ_h$ over $\mathcal X_h$ which, for every $D\in\mathcal D$, allows it to strictly rank feasible subsets of $X_h^D$. That is, $\succ_h$ is a binary relation on $\XX_h$ such that its restriction to $\XX_h^D$ is a linear order for every $D \in \DD$. 

A \textbf{choice rule} for hospital $h$ assigns to each set of contracts $Y$ such that $Y\subseteq X_h^D$ for some $D\in\DD$ a feasible subset of $Y$. The preferences of hospital $h$ induce a choice rule $C_h$ that selects the unique feasible subset of $Y$ that $h$ ranks above all other feasible subsets of $Y$. We will often use the term \textbf{menu} when we think of $Y\subseteq X_h^D$ as a set from which $h$ is making a choice.

We call a tuple $(\Theta, \DD, H, T, (\succ_h)_{h\in H})$ an \textbf{environment}, and given any  environment, we define a \textbf{problem} as a pair $(D,\bm R)$, where $D\in\DD$ is an admissible population and $\bm R=(R_d)_{d\in D}$ is a profile of doctors' preferences. In any feasible outcome, a doctor $d$ can have at most one contract, therefore her preference relation is a linear order $R_d$ over singleton sets and the empty set, where the empty set
can be thought of as her outside option. Denoting by $P_d$ the strict part of $R_d$, we say a contract $x$ with $\mathsf{d}(x)=d$ is \textbf{acceptable} to $d$ if and only if $\{x\}\mathrel{P_d}\varnothing$.

Given a problem $(D, \bm{R})$, we call any feasible set of contracts $Y \subseteq X^D$ a \textbf{feasible outcome}. A \textbf{mechanism} $\varphi$ assigns to each problem $(D,\bm R)$ a feasible outcome $\varphi(D,\bm R)\subseteq X^D$.

\begin{remark}\label{rem:flexibility}
A common type space provides flexibility in modeling different applications. A type can record all attributes relevant to any hospital, while each hospital's preferences may depend on only some of them. For example, in college admissions, some programs may rank applicants by a common exam score, while others use program-specific scores or eligibility criteria for reserved seats. In labor markets, a worker's type may include each firm's own estimate of the worker's productivity.

The family $\DD$ of admissible populations provides additional flexibility. It may contain all finite subsets of $\Theta$, but it also allows hospitals' preferences to be defined only for populations satisfying certain restrictions. For example, in centralized school admissions, where schools have strict priority rankings over students, possibly obtained through tie-breaking, $\mathcal{D}$ can be restricted to populations in which no two students have the same priority type at any school.
\end{remark}

\subsection{Stability and strategy-proofness}

A feasible outcome $Y\subseteq X^D$ is \textbf{individually rational} if no doctor and no hospital unilaterally prefers to drop a contract. That is, for each $d\in D$, $Y_d \mathrel{R_d} \varnothing$, and for each $h\in H$, $C_h(Y_h)=Y_h$. 
A non-empty set $Z \subseteq X_h^D$ \textbf{blocks} $Y$ at hospital $h$ if every contract in $Z$ would belong to the hospital's choice if the hospital were to choose from the menu which combines its existing contracts in $Y$ with $Z$, and every doctor involved in $Z$ strictly prefers her contract in $Z$ to her outcome in $Y$. That is, $Z\subseteq C_h(Y_h \cup Z)$, and for every $z\in Z$, 
$\{z\} \mathrel{P_{\mathsf{d}(z)}} Y_{\mathsf{d}(z)}.$ A feasible outcome $Y$ is \textbf{stable} if it is individually rational and not blocked. Given an environment $(\Theta,\DD,H,T,(\succ_h)_{h\in H})$, a mechanism $\varphi$ is \textbf{stable} if for every problem $(D,\bm R)$, the outcome $\varphi(D,\bm R)$ is a stable outcome.

A mechanism $\varphi$ is \textbf{strategy-proof} (for doctors) if no doctor can ever unilaterally misreport her preferences and obtain a contract she likes more than the contract she would receive by truthful reporting. Formally, for each problem $(D,\bm R)$, each $d\in D$, and each preference relation $R'_d$ for doctor $d$,
\[
\varphi_d(D,\bm R)
\ \mathrel{R_d} \ 
\varphi_d(D,(R'_d,\bm R_{-d})),
\]
where $\varphi_d(D,\bm R)$ denotes doctor $d$'s outcome under $\varphi(D,\bm R)$.

A mechanism $\varphi$ is \textbf{group strategy-proof} (for doctors) if no group of doctors can jointly misreport their preferences so that every member of the group obtains a strictly preferred outcome.%
\footnote{A stronger notion also rules out joint misreports that make every member weakly better off and at least one member strictly better off. Even in one-to-one matching without contracts, the DA mechanism fails this stronger requirement \citep{roth90}.}
Formally, there is no problem $(D,\bm R)$, nonempty $D'\subseteq D$, and profile $\bm R'_{D'}=(R'_d)_{d\in D'}$ of preference relations for doctors in $D'$ such that
\[
\varphi_d\bigl(D,(\bm R'_{D'},\bm R_{-D'})\bigr)
\ \mathrel{P_d} \ 
\varphi_d(D,\bm R)
\qquad \text{for every } d\in D'.
\]

\subsection{Cumulative offer and deferred acceptance}

Given a problem $(D,\bm R)$, the \textbf{Cumulative Offer (CO) algorithm} \citep{hatfi04} proceeds as follows.

\begin{quote}
\noindent\textbf{Step 0:}  Initialize the set of contracts held by the hospitals as $Z^0=\varnothing$.

\medskip
\noindent\textbf{Step $t\geq 1$:} Each doctor $d\in D\setminus \mathsf{d}(Z^{t-1})$ offers her most-preferred acceptable contract that she has not previously offered, if one exists. Let $Y^t$ denote the set of contracts offered at step $t$.

If $Y^t=\varnothing$, the algorithm terminates with outcome $Z^{t-1}$. Otherwise, for each hospital $h$, let
\[
Z_h^t=C_h\!\left(\bigcup_{i=1}^tY^i_h\right),
\qquad
Z^t=\bigcup_{h\in H}Z^t_h.
\]
Proceed to Step $t+1$.
\end{quote}

We obtain the (doctor-proposing) \textbf{Deferred Acceptance (DA) algorithm}
\citep{gale62} by modifying the hospitals' menus in the above algorithm as follows. 
At each step $t\geq 2$, hospitals choose from the contracts held at the previous step together with the newly offered contracts, rather than from all contracts offered so far. Thus, replacing
\[
Z_h^t=C_h\!\left(\bigcup_{i=1}^tY^i_h\right)
\quad\text{with}\quad
Z_h^t=C_h(Z^{t-1}_h\cup Y^t_h)
\]
in step $t$ of the algorithm yields the DA algorithm. The DA algorithm returns a feasible outcome for every problem and defines the \textbf{DA mechanism}. The CO algorithm defines the \textbf{CO mechanism} in environments where it returns a feasible outcome for every problem.

%%%%%%%%%%%%%%%%%%%%
%%%%%%%%%%%%%%%%%%%% DENSE PREFERENCES 
%%%%%%%%%%%%%%%%%%%%
\section{Dense Preferences}
\label{sec:dense}

We begin by formalizing what it means for a hospital's preferences to treat two doctors similarly. Given any $h\in H$, $d,d'\in\Theta$, and feasible $Y\subseteq\Theta\times\{h\}\times T$, we denote by $Y_{d\to d'}$ the set of contracts obtained from $Y$ by replacing $d$ with $d'$ in the contract involving $d$, if any. Formally,
\[
Y_{d\to d'}
=
(Y\setminus Y_d)
\cup
\{(d',h,t):(d,h,t)\in Y_d\}.
\]

\begin{definition}
Given $h\in H$ and $D\in\DD$, a type $d'\in\Theta\setminus D$ is \textbf{similar to $d\in D$ relative to $D$} if $D\cup\{d'\}\in\DD$ and
for any two feasible sets $Y,Z\subseteq X_h^D$,
\[
Y\succ_h Z
\quad\Longleftrightarrow\quad
Y_{d\to d'}\succ_h Z_{d\to d'}.
\]
\end{definition}

Similarity is hospital-specific: different hospitals may consider different doctors similar. It also depends on the reference population; for instance, $h$ may consider $d'$ similar to $d$ relative to $D$, but not relative to a larger population.

\begin{definition}
The preferences $\succ_h$ are \textbf{dense} if for every $D\in\DD$ and every $d\in D$, there exists a type $d'\in\Theta\setminus D$ similar to $d$ relative to $D$.   
\end{definition}

Density formalizes the idea that for every doctor $d$ in any admissible population, there is another conceivable doctor $d'$ who would play the same role as $d$ in the hospital's preferences if she were to join the population. Thus, no doctor's role in these preferences is unique to that doctor. Density has a direct implication for the induced choice rule: replacing a doctor with a similar type preserves the hospital's choices from feasible menus, up to the corresponding replacement. Formally:

\begin{lemma}
\label{lem:replacement}
Let $C_h$ be the choice rule induced by dense preferences. For every $D\in\DD$ and $d\in D$, if $d'$ is similar to $d$ relative to $D$, then for every feasible $Y\subseteq X_h^D$,
\[
C_h(Y_{d\to d'})=C_h(Y)_{d\to d'}.
\]
\end{lemma}

To see why, note that replacing $d$ with $d'$ establishes a one-to-one correspondence between the subsets of $Y$ and those of $Y_{d\to d'}$. By similarity, this correspondence preserves all preference comparisons and hence the hospital's choice.

Lemma~\ref{lem:replacement} motivates defining density directly for choice rules through preservation of choices from feasible menus. This formulation does not require rationalizability by a preference relation and is useful in applications where the primitive, such as a school's selection procedure, is a choice rule.

\begin{definition}
\label{def:choice_density}
A choice rule $C_h$ is \textbf{dense} if for every $D\in\DD$ and every $d\in D$, there exists $d'\in\Theta\setminus D$ such that $D\cup\{d'\}\in\DD$ and, for every feasible $Y\subseteq X_h^D$,
\[
C_h(Y_{d\to d'})=C_h(Y)_{d\to d'}.
\]
\end{definition}

By Lemma~\ref{lem:replacement}, the choice rule induced by dense preferences is dense. While we take hospitals' preferences as primitives in the main text, we also show in Appendix~\ref{app:choice} that our main results extend to dense choice rules satisfying \textit{irrelevance of rejected contracts (IRC)}.%
\footnote{A choice rule $C$ satisfies IRC \citep{aygson2013} if for any set of contracts $Y$ and any $y\in Y$, $y\notin C(Y)$ implies $C(Y\setminus\{y\})=C(Y)$. \citet{alkan03} study this property under the earlier name \emph{consistency}. IRC is automatically satisfied by choice rules induced by preferences.}

Density requires no metric or topology on the type space, as the following example illustrates.

\begin{example}\label{ex:terms_first}
Consider a college with two positions. Students can be admitted under two contractual terms: funded ($f$) and unfunded ($u$), so $T=\{f,u\}$. Each student has two attributes: a funding eligibility status, either eligible ($e$) or not eligible ($n$), and a priority score in $\mathbb R$. Thus, $\Theta=\{e,n\}\times\mathbb R$. The admissible populations $\mathcal D$ consist of all finite populations with distinct priority scores. The college selects contracts from any menu in two stages. First, it considers only funded contracts and selects the one involving the highest-priority eligible student, if any. It then fills its remaining positions with unfunded contracts involving students not already selected, in order of priority.

This choice rule is dense. For any student $d$ in an admissible population $D$, choose $d'\in\Theta\setminus D$ such that $d'$ has the same funding eligibility status as $d$ and a priority score sufficiently close to that of $d$ to preserve their ranking relative to every other student in $D$. Since the college's choice rule depends only on funding eligibility and relative priorities, replacing $d$ with $d'$ in any menu of contracts preserves the college's choices under the corresponding replacement.
\end{example}

This example is deliberately simple, yet the principle behind what makes these preferences dense is strikingly general. Many institutional preferences depend only on doctors' categorical attributes (such as eligibility or seniority), their relative positions in priority rankings, and contractual terms. We formalize this idea below.

\subsection{Rank-based preferences}

Let $\Theta=A\times\RR^K$, where $A$ is a set of categorical attributes and each doctor has $K\geq 1$ priority scores. Let $\DD$ consist of all finite populations in which no two doctors share a score in any coordinate. A bijection $\phi:D\to D'$ between two admissible populations is \emph{order-preserving} if it preserves each doctor's categorical attributes and the ranking of doctors in each score coordinate.

The preferences $\succ_h$ are \textbf{rank-based} if, for every order-preserving bijection $\phi:D\to D'$ and every $Y,Z\in\XX_h^D$,
\[
Y\succ_h Z
\quad\Longleftrightarrow\quad
\phi(Y)\succ_h\phi(Z),
\]
where $\phi$ acts on contracts by replacing each doctor $d$ with $\phi(d)$, leaving contractual terms unchanged. Similarly, a choice rule $C_h$ is \emph{rank-based} if, for every such bijection and every menu $Y\subseteq X_h^D$,
\[
C_h(\phi(Y))=\phi(C_h(Y)).
\]

\begin{proposition}\label{prop:rank-based-density}
Rank-based preferences and rank-based choice rules are dense.
\end{proposition}

To see this, note that for any doctor $d$ in an admissible population, there is another type $d'$ with the same categorical attributes and distinct but sufficiently close scores to those of $d$ so that replacing $d$ with $d'$ does not change any of the score rankings. This replacement preserves the hospital's choices up to the corresponding replacement, as required by density.%
\footnote{Density can also arise from continuity in quantitative attributes. Suppose that a hospital's strict preferences are represented by a utility function that is continuous in doctors' quantitative attributes, holding categorical attributes and contractual terms fixed. Within any admissible population, there are only finitely many preference comparisons, and each strict utility inequality survives a sufficiently small change in one doctor's quantitative attributes. Hence, density follows if, for every admissible population $D$ and every $d\in D$, there are types $d'\notin D$ with the same categorical attributes and arbitrarily close quantitative attributes such that $D\cup\{d'\}\in\DD$.}

For example, in the assignment of US Army cadets to military branches, contractual terms specify service commitments. In the system studied by \citet{sonmez13}, cadets are ranked by a common order-of-merit list, and additional service commitments can improve their priority for a fixed share of positions. The redesigned system studied by \citet{greenberg_army} replaces the common list with branch-specific baseline priorities, ranking cadets first by a branch-assigned talent tier (high, medium, or low) and then by order of merit, and uses tiered priority orderings over cadet--contract pairs for the positions that can be assigned with additional service. Both systems fall within the class described above. So do school choice in Boston \citep{duretal2018}, Chicago \citep{dur_pathak_sonmez_2020}, and New York City \citep{abdulka05b}, admissions to Brazilian federal universities \citep{aygun-bo_2021}, reservation systems in India \citep{aygun22,sonmez_yenmez_india}, and the Israeli psychology master's match \citep{israeli}. Density is not limited to the applications discussed above: it appears to be a general feature of institutional choice rules in market design. 

\subsection{What does density restrict?}

So far, we have discussed how density arises in applications. In the standard fixed-population model, density is not defined. We can nevertheless ask whether the fixed population can be viewed as a draw from a larger type space and whether the preferences over this population can be obtained as the restriction of a dense preference relation.

Fix a hospital $h$, a finite nonempty population $D^0$, and a strict preference relation $\succ^0$ over the feasible subsets of $X^0=D^0\times\{h\}\times T$. We say $\succ_h$ is a {\bf dense extension} of $\succ^0$ if there exists a type space $\Theta$ and a family $\DD$ of admissible populations containing $D^0$ such that $\succ_h$ is dense and coincides with $\succ^0$ on feasible subsets of $X^0$.  

\begin{proposition}\label{prop:extension}
Any preference relation in a fixed-population model has a dense extension.
\end{proposition}

While density alone does not impose any restriction on preferences within a fixed population, it has implications when we view that population as part of a family of conceivable populations. In particular, as we illustrate in the example below, density fails if some type occupies a role in the hospital's preferences that no other conceivable type can replicate.

\begin{example}\label{ex:non_dense}
Consider a unit-demand hospital, two contractual terms, $\alpha$ and $\beta$, and doctors with distinct types in $\RR$, where all finite populations are admissible. A doctor is eligible for term $\alpha$ if and only if she is of type $\geq 1$, and is eligible for term $\beta$ if and only if she is of type $\leq 1$. Note that there is a unique type, namely $d=1$, who is eligible for both terms. From any set of available contracts, the hospital chooses an eligible contract if one exists, breaking ties first by favoring $\alpha$ over $\beta$, and then favoring higher types over lower.

This choice rule is not dense. Consider a population consisting of a single doctor $d=1$. From both menus $\{(d,h,\alpha)\}$ and $\{(d,h,\beta)\}$, the hospital will choose her. However, replacing $d$ with $d'$ cannot preserve the hospital's choices from both menus, because any other type $d'$ has a score either above or below $1$, and is therefore ineligible for one of the two terms. Thus, no doctor $d'\neq d$ can replicate the choices from these two menus.
\end{example}

%%%%%%%%%%%%%%%%%%%%
%%%%%%%%%%%%%%%%%%%% MAIN RESULTS 
%%%%%%%%%%%%%%%%%%%%
\section{Main Results}
\label{main_results}

Restricting attention to dense preferences, we characterize, in a maximal-domain sense, the preferences that guarantee the existence of a stable outcome and of a stable and strategy-proof mechanism. The characterizing conditions are sufficient, and if one hospital violates them, the guarantee fails for some dense, unit-demand preferences of the other hospitals. In both cases, the conditions restrict hospitals’ choices only from feasible menus.

\subsection{Existence of stable outcomes}

In the fixed-population matching-with-contracts model, a stable outcome exists whenever every hospital's choice rule satisfies the following condition called \textit{substitutes} \citep{hatfi04}. Recall that $C_h$ denotes the choice rule induced by hospital $h$'s preferences.

\begin{definition}
The preferences of hospital $h$ satisfy \textbf{substitutes} if for each $D\in\DD$, each $Y\subseteq X_h^D$, and each distinct $x,y\in Y$,
\[
x\in C_h(Y)
\quad\Longrightarrow\quad
x\in C_h(Y\setminus\{y\}).
\]

The preferences of hospital $h$ satisfy \textbf{weak substitutes} \citep{hatfield2008matching} if the same condition is required only for feasible sets: for each $D\in\DD$, each feasible $Y\subseteq X_h^D$, and each distinct $x,y\in Y$,
\[
x\in C_h(Y)
\quad\Longrightarrow\quad
x\in C_h(Y\setminus\{y\}).
\]
\end{definition}

Unlike substitutes, weak substitutes restricts choices only from feasible menus. It is necessary for the existence of stable outcomes in a maximal-domain sense, but not sufficient in the fixed-population model \citep{hatfield2008matching}. We show that, under density, it is
both sufficient and necessary in a maximal-domain sense.

\subsubsection{Sufficiency}

\begin{theorem}\label{thm:characterization_stable_richness}
Let $(\Theta,\DD,H,T,(\succ_h)_{h\in H})$ be an environment where each hospital has dense preferences. If the preferences of each hospital satisfy weak substitutes, then for each problem $(D,\bm{R})$ a stable outcome exists. Moreover, the DA mechanism coincides with the CO mechanism and is stable.
\end{theorem}

Although DA and weak substitutes concern only choices from feasible menus, stability can also depend on choices from infeasible menus, which arise when evaluating potential blocking deviations. The key idea of the proof is to use density to relate choices from potentially infeasible menus in a given market to choices from feasible menus in other markets. Weak substitutes has implications for choices from the latter, and density implies that some of those implications are mirrored by choices from arbitrary menus in the original market. Exploiting this discipline, we show that, under density, weak substitutes implies {\em observable substitutes} \citep{hatfield_et_al_2021}, a condition that guarantees the existence of stable outcomes.

More precisely, fix a hospital $h$ and an admissible population $D$. Using density of $\succ_h$, we can associate each contract involving a doctor in $D$ with a contract involving a distinct, similar doctor in an enlarged population. We call such a mapping an embedding. The key property of an embedding is that it maps every menu in the original population, whether feasible or not, to a feasible menu in the enlarged population. Weak substitutes, by definition, restricts choices from these latter menus. There are multiple ways to construct such embeddings, depending on which similar doctors are selected. We use these embeddings to construct a {\em pseudo choice rule} for the original population: a contract is selected whenever its image is chosen under at least one embedding. Unlike a choice rule, this rule can select multiple contracts associated with a doctor.%
\footnote{A \emph{pseudo choice rule} for hospital $h$ maps each $Y\subseteq X_h^D$ to a subset of $Y$. In other words, it generalizes the notion of a choice rule by allowing the image of $Y$ to contain multiple contracts associated with the same doctor.}
But we show that whenever this pseudo choice rule selects a feasible set, its choice coincides with the original choice rule, even if the menu itself is infeasible. Moreover, it satisfies substitutes and IRC, and therefore is a ``substitutable completion" of the original choice rule in the sense of \citet{hidden}. We use these observations to conclude that the original choice rule satisfies observable substitutes, and therefore a stable outcome exists.

\citet{hatfield2008matching} show that weak substitutes does not guarantee the existence of a stable outcome in the fixed-population model. Their counterexample specifies the hospital's preferences as an abstract ranking over sets of contracts involving three particular doctors, without an economic interpretation. Below, we provide one possible interpretation, where the hospital's preferences are about attributes, and explain how a ``hidden complementarity'' in their example violates weak substitutes once we expand the market, using density, with one additional doctor.

\begin{example}\label{ex:staffing}
Let $T=\{t,t^*\}$, where $t$ represents a part-time position (16 hours a week) and $t^*$ a full-time position (40 hours a week). Each doctor's type is her priority score, so $\Theta=\RR$, and $\DD$ consists of all finite populations. Hospital $h$ has a weekly budget of 48 staff-hours. It seeks to cover as many hours as possible within this budget, breaking ties lexicographically in favor of higher-priority doctors, and ranks sets exceeding the budget below the empty set. Thus, three part-time doctors (48 hours) are preferred to one full-time doctor (40 hours), who is preferred to two part-time doctors (32 hours); employing one full-time and one part-time doctor would exceed the budget. These preferences are dense for the same reason as in Example~\ref{ex:terms_first}: they depend only on contractual terms and relative priorities.

Consider a population $D=\{d_1,d_2,d_3\}$ with $d_1>d_2>d_3$, and write $x=(d_1,h,t)$, $y=(d_2,h,t)$, $y^*=(d_2,h,t^*)$, $z=(d_3,h,t)$, and $z^*=(d_3,h,t^*)$. The hospital's choices exhibit a complementarity among part-time contracts:
\[
C_h(\{x,y,z,y^*\})=\{x,y,z\}
\qquad\text{but}\qquad
C_h(\{y,z,y^*\})=\{y^*\}.
\]
Both menus are infeasible, since $d_2$ appears under two contractual terms. This complementarity does not violate weak substitutes within $D$: a feasible menu containing a full-time contract can contain at most two part-time contracts, so the complementarity cannot arise on feasible menus in this population. Indeed, the hospital's preferences satisfy weak substitutes on $X_h^D$.

Restricted to menus involving these five contracts, the hospital's choices coincide with those in the counterexample of \citet{hatfield2008matching}, which we use in the proof of Proposition~\ref{prop:feasible-menus}. As shown explicitly in that proof, with a second hospital and suitable doctors' preferences, no stable outcome exists.

Now consider a fourth doctor $d_4$ with $d_1>d_4>d_3$, and let $w=(d_4,h,t)$. For the same reason as in Example~\ref{ex:terms_first}, $d_4$ is similar to $d_2$ relative to $D$. Replacing $y$ with $w$ makes both menus considered above feasible, and a direct computation shows that the hospital's choices mirror those from before, with $w$ in place of $y$:
\footnote{Such mirroring does not follow from density in general, because the new menus still contain $d_2$'s contract $y^*$. That is why, in the proof of Theorem~\ref{thm:characterization_stable_richness}, we combine choices across all embeddings. In this example, however, all subsets that become feasible after the replacement contain both $w$ and $y^*$ and therefore exceed the budget. For subsets that were already feasible, replacing $y$ with $w$ leaves the total staff-hours unchanged.}
\[
C_h(\{x,w,z,y^*\})=\{x,w,z\}
\qquad\text{but}\qquad
C_h(\{w,z,y^*\})=\{y^*\}.
\]
Hence, weak substitutes fails in the enlarged population $D\cup\{d_4\}$. The underlying complementarity in the hospital's preferences becomes visible once we check what would happen in the presence of one additional doctor.
\end{example}

Example~\ref{ex:staffing} shows how an attribute-based reading changes the interpretation of the counterexample. Read as a staffing rule, the hospital's preferences apply to any population, not only to the three doctors of the original example. Within those three doctors, the complementarity appears only on infeasible menus, so weak substitutes holds; once a fourth doctor is present, it appears on feasible menus and violates weak substitutes. This conclusion does not depend on the particular interpretation: by Theorem~\ref{thm:characterization_stable_richness}, any dense extension of the counterexample's preferences must violate weak substitutes in some admissible population, since otherwise, with the other hospitals' preferences extended as in Lemma~\ref{lem:auxiliary_preferences} in Appendix~\ref{app:necessity}, a stable outcome would exist in the original three-doctor problem.

In fact, without density, no weakening of substitutes stated on feasible menus alone can guarantee the existence of a stable outcome. Say that a condition on preferences \emph{restricts only feasible menus} if whenever two preference relations induce the same choice from every feasible menu, either both satisfy it or neither does.

\begin{proposition}\label{prop:feasible-menus}
Fix $(\Theta,\DD,H,T)$ with $|H|\geq 2$ and $|T|\geq 2$, such that $\DD$ contains a population of at least three doctors. Every condition that is implied by substitutes and guarantees the existence of stable outcomes restricts choices from infeasible menus.
\end{proposition}

The proposition applies in particular to the fixed-population model. Under density, by contrast, weak substitutes suffices for stability (Theorem~\ref{thm:characterization_stable_richness}).

\subsubsection{Necessity}

We establish necessity in a maximal-domain sense, as is standard in the literature.\footnote{One of the earliest instances of this maximal-domain approach is \citet{gul99}, who establish the necessity of gross substitutes for the existence of Walrasian equilibrium with indivisible goods.} Given any hospital whose preferences violate weak substitutes, there exists a market where all other hospitals have unit-demand preferences, and therefore satisfy weak substitutes, yet no stable outcome exists.\footnote{A hospital $h$ has \emph{unit-demand preferences} if $|C_h(Y)|\leq 1$ for every $D\in\DD$ and $Y\subseteq X_h^D$.}

\begin{theorem}\label{thm:necessity_stability}
Fix $(\Theta,\DD,H,T)$ with $|H|\geq 2$, and suppose some hospital $h$ has dense preferences $\succ_h$ that violate weak substitutes. Then there exist dense, unit-demand preferences for every other hospital, an admissible population $D\in\DD$, and a profile of doctor preferences $\bm R$ such that the problem $(D,\bm R)$ has no stable outcome.
\end{theorem}

This result builds on and strengthens the necessity result of \citet[Proposition~1]{hatfield2008matching} by showing that the argument extends to our environment, where hospitals' preferences must satisfy density across populations.

\subsection{Existence of stable and strategy-proof mechanisms}

Existence of a stable outcome alone does not ensure the existence of a strategy-proof mechanism. In the fixed-population model, the CO mechanism is stable and strategy-proof when hospitals' preferences satisfy substitutes and the following condition \citep{hatfi04}.

\begin{definition}
The preferences of hospital $h$ satisfy \textbf{size monotonicity}\footnote{In the context of matching without contracts, this property was first introduced by \citet{Alkan2002} as \emph{cardinal monotonicity}, later called \emph{size monotonicity} by \citet{alkan03}, and the \emph{law of aggregate demand} by \citet{hatfi04}.} if for each $D\in\DD$ and each $Y,Z\subseteq X_h^D$,
\[
Y\subseteq Z\quad\Longrightarrow\quad |C_h(Y)|\le|C_h(Z)|.
\]
They satisfy \textbf{weak size monotonicity} if this condition holds for all feasible $Y,Z\subseteq X_h^D$.
\end{definition}

Like weak substitutes, weak size monotonicity restricts choices only from feasible menus. We show that, under density, the two conditions together are both sufficient and necessary in a maximal-domain sense for the existence of a stable and strategy-proof mechanism.

\subsubsection{Sufficiency}

\begin{theorem}\label{thm:characterization_stable_strategy_proof_richness}
Let $(\Theta,\DD,H,T,(\succ_h)_{h\in H})$ be an environment where each hospital has dense preferences. If the preferences of each hospital satisfy weak substitutes and weak size monotonicity, then a stable and strategy-proof mechanism exists. Moreover, the DA mechanism coincides with the CO mechanism, is the unique stable and strategy-proof mechanism, and is group strategy-proof.
\end{theorem}

The proof builds on the construction underlying Theorem~\ref{thm:characterization_stable_richness}, but with an important difference: rather than combining choices across multiple embeddings, we fix a single embedding for each hospital and use it to define a pseudo choice rule. This rule satisfies both substitutes and size monotonicity and agrees with the original choice rule on feasible menus. However, unlike the pseudo choice rule we constructed in the proof of Theorem \ref{thm:characterization_stable_richness}, it need not be a substitutable completion: its choice behavior may differ from that of the original choice rule even when the chosen set is feasible.%
\footnote{Once the existence of a stable and strategy-proof mechanism is established, uniqueness also follows from \citet{hirata-kasuya-2017}, who show that there exists at most one stable and strategy-proof mechanism whenever hospitals’ choice rules satisfy IRC. That this mechanism is the DA mechanism, however, does not follow from their results, since a doctor-optimal stable outcome need not exist under our conditions.} Nevertheless, since DA presents hospitals only with feasible menus, the DA mechanism under the original choice rules coincides with the DA mechanism under these pseudo choice rules. This allows us to exploit the substitutes and size monotonicity properties of the pseudo choice rules to establish group strategy-proofness, and hence strategy-proofness, via a result by \citet{ravi_isomorphism}.\footnote{The proofs of both sufficiency results require density only relative to populations below a finite size. More precisely, for markets with up to $n$ doctors, it suffices that hospitals' preferences be defined for admissible populations of up to $n(|T|+1)$ doctors, satisfy density relative to smaller admissible populations, and satisfy weak substitutes (and, for stable and strategy-proof design, weak size monotonicity) on admissible populations up to this bound.}

Under substitutes and size monotonicity, the CO mechanism is group strategy-proof \citep{hatkoj09}. In contrast, the conditions of \citet{hatfield_et_al_2021} alone do not guarantee group strategy-proofness \citep{Kasuya2021}. The conclusion of Theorem~\ref{thm:characterization_stable_strategy_proof_richness} also extends to dense choice rules satisfying IRC (Appendix~\ref{app:choice}).

As in other matching-with-contracts models with weakened substitutability conditions \citep{hatkoj10}, the set of stable outcomes need not form a lattice or contain a doctor-optimal outcome. Appendix~\ref{app:structure} shows that these properties, as well as the rural hospitals theorem, can fail even under density, weak substitutes, and weak size monotonicity. Nevertheless, under these conditions, DA is the unique stable and strategy-proof mechanism.

\subsubsection{Necessity}

We show that the sufficient conditions in Theorem~\ref{thm:characterization_stable_strategy_proof_richness} are also necessary in a maximal-domain sense.\footnote{The restriction $|T|>1$ is used only to obtain the necessity result while keeping the original environment, and in particular the type space $\Theta$, fixed. When $|T|=1$, the model reduces to matching without contractual terms.}

\begin{theorem}\label{thm:necessity_stable_strategy_proof}
Fix $(\Theta,\DD,H,T)$ with $|H|\geq 2$ and $|T|>1$, and suppose that hospital $h\in H$ has dense preferences $\succ_h$ that violate weak substitutes or weak size monotonicity. Then there exist dense, unit-demand preferences for every other hospital such that no stable and strategy-proof mechanism exists.
\end{theorem}

This result extends the necessity result of \citet{hatfield_et_al_2021} to our environment, showing that violations of weak substitutes or weak size monotonicity remain obstacles to stable and strategy-proof mechanisms even when hospitals' preferences are required to satisfy density.

Together, Theorem~\ref{thm:characterization_stable_strategy_proof_richness} and Theorem~\ref{thm:necessity_stable_strategy_proof} show that, under density, weak substitutes and weak size monotonicity characterize the largest preference domain which contains unit-demand preferences and guarantees the existence of a stable and strategy-proof mechanism. Relative to \citet{hatfield_et_al_2021}, density allows observable substitutes to be replaced by weak substitutes and eliminates the need for non-manipulability via contractual terms.\footnote{We explain in Appendix~\ref{sec:hatfield_et_al_example} why their fixed-population counterexample establishing the necessity of that condition does not extend to dense preferences satisfying weak substitutes and weak size monotonicity.} The proof also reveals that under the conditions of Theorem~\ref{thm:characterization_stable_strategy_proof_richness}, the CO and DA mechanisms coincide and are stable and strategy-proof.

%%%%%%%
%%%%%%% Implications
%%%%%%%
\section{Implications for Analysis and Design}\label{sec:toolkit}

We first clarify how our framework relates to prominent conditions developed to establish stability and strategy-proofness in the fixed-population model (Section~\ref{sec:equivalences}). We then explain how our results simplify the formulation of institutional choice procedures and the verification of stability and incentive guarantees in applications (Section~\ref{sec:verification}).

\subsection{Connections to existing conditions}\label{sec:equivalences}

Viewing preferences as defined across populations clarifies how the conditions developed to establish stability in the fixed-population model relate to one another and to ours. We focus on two prominent approaches: \textit{observable substitutes} and \textit{substitutable completability}.

Given $D\in\DD$, an \emph{offer process} for hospital $h$ is a sequence of distinct contracts $(x_1,\ldots,x_M)$ in $X_h^D$. An offer process is \emph{observable} if $\mathsf{d}(x_m)\notin \mathsf{d}\bigl(C_h(\{x_1,\ldots,x_{m-1}\})\bigr)$ for each $m\in\{1,\ldots,M\}$. Note that any ordering of a feasible menu constitutes an observable offer process.

\begin{definition}\label{def:observable-substitutes}
The preferences $\succ_h$ satisfy \textbf{observable substitutes} \citep{hatfield_et_al_2021} if for each $D\in\DD$, each observable offer process $(x_1,\ldots,x_M)$, each $m\in\{2,\ldots,M\}$, and each $x\in\{x_1,\ldots,x_{m-1}\}$,
\[
x\notin C_h(\{x_1,\ldots,x_{m-1}\})
\quad\Longrightarrow\quad
x\notin C_h(\{x_1,\ldots,x_m\}).
\]
\end{definition}

\begin{definition}\label{def:substitutable-completion}
Given $D\in\DD$, a \textbf{substitutable completion} \citep{hidden} of $C_h$ on $X_h^D$ is a function $\widehat C_h$ that assigns to each $Y\subseteq X_h^D$ a possibly infeasible subset of $Y$, satisfies substitutes and IRC, and satisfies $\widehat C_h(Y)=C_h(Y)$ whenever $\widehat C_h(Y)$ is feasible. The preferences $\succ_h$ satisfy \textbf{substitutable completability} if $C_h$ admits a substitutable completion on $X_h^D$ for every $D\in\DD$.
\end{definition}

\begin{corollary}\label{cor:equivalences}
Under density, weak substitutes, observable substitutes, and substitutable completability are equivalent.
\end{corollary}

\citet{hirata_et_al_2023} introduce \emph{strong observable substitutes}, which requires substitutability across nested menus that can arise in potentially different observable offer processes. Since this condition is implied by substitutable completability and implies observable substitutes, it is also equivalent to the three conditions in Corollary~\ref{cor:equivalences} under density.

When choice rules rather than preferences are the primitives, the equivalence between weak substitutes and observable substitutes continues to hold under density and IRC, but substitutable completability need not follow (Example~\ref{exC:no_completion} in Appendix~\ref{app:choice}). Figure~\ref{fig:hierarchy} summarizes the relationships among
these conditions for preferences, including bilateral and unilateral substitutes \citep{hatkoj10}.\footnote{\citet{kadam2017} shows that unilateral
substitutes implies substitutable completability.} Even under density, weak substitutes does not imply bilateral substitutes (Appendix~\ref{sec:bilateral_example}).

\begin{figure}[!t]
\centering
\includegraphics[width=0.95\textwidth]{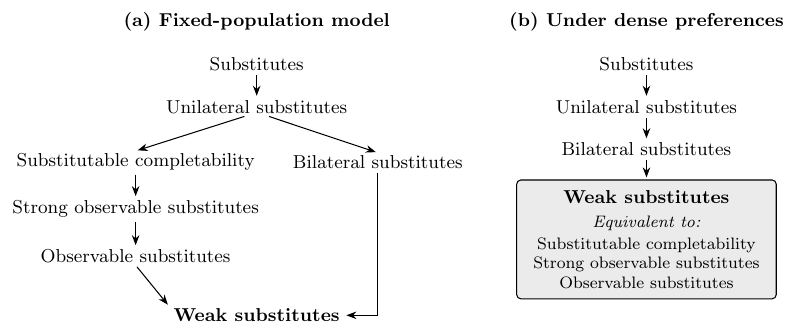}
\caption{Relationships among substitutability conditions. Arrows denote implications.}
\label{fig:hierarchy}
\end{figure}

While density alone imposes no restriction on preferences within a fixed population (Proposition~\ref{prop:extension}), combining density with weak substitutes yields an exact fixed-population characterization.

\begin{proposition}\label{prop:completion_representation}
Fix a hospital $h$ and a finite nonempty population $D^0$. Let $\succ^0$ be a strict preference relation over the feasible
subsets of $X^0=D^0\times\{h\}\times T$. The induced choice rule admits a substitutable completion if and only if $\succ^0$ admits a dense extension satisfying weak substitutes.
\end{proposition}

\citet{hidden} interpret substitutable completability in terms of underlying substitutable preferences in a many-to-many matching model. Proposition~\ref{prop:completion_representation} provides an alternative interpretation entirely within the many-to-one framework: preferences over a fixed population admit a substitutable completion precisely when they can arise from dense preferences satisfying weak substitutes.

\subsection{Guiding institutional design}\label{sec:verification}

Institutions often specify choice procedures based on priorities, reserves, and eligibility criteria for arbitrary pools of applicants, including those in which an applicant applies under several contractual terms. If preferences are dense, checking weak substitutes suffices to guarantee the existence of stable outcomes. Moreover, the DA outcome depends only on choices from these menus. This leaves institutions flexibility in specifying choices from infeasible menus, provided that density and choices from feasible menus are preserved.

\begin{corollary}\label{cor:feasible_design}
Fix a profile of dense hospital preferences satisfying weak substitutes. For every profile of dense hospital preferences inducing the same choices from feasible menus across all admissible populations,
\begin{enumerate}[label=(\roman*)]
\item the DA mechanism remains unchanged and is stable;
\item if these preferences also satisfy weak size monotonicity, the DA mechanism is the unique stable and strategy-proof mechanism and is group strategy-proof.
\end{enumerate}
\end{corollary}

The DA mechanism remains unchanged because it operates only on feasible menus. Since weak substitutes and weak size monotonicity restrict choices only from such menus, the remaining conclusions follow directly from Theorems~\ref{thm:characterization_stable_richness} and~\ref{thm:characterization_stable_strategy_proof_richness}. The following example illustrates how our characterizations simplify institutional design and verification relative to existing approaches in the fixed-population model.

\begin{example}\label{ex:priority_staffing}
A hospital recruits doctors for two departments, each with a fixed capacity. Contractual terms specify a department and a shift (morning or evening). Each doctor is either junior or senior and has a qualification score. Thus, $\Theta=\{\text{junior},\text{senior}\}\times\RR$, and $\DD$ consists of all finite populations with distinct qualification scores.

The hospital prefers every nonempty feasible set of contracts satisfying departmental capacity constraints to the empty set. Among acceptable sets of contracts involving different teams of doctors, it prefers the one whose team contains the highest-scoring doctor in the symmetric difference. When two acceptable sets of contracts involve the same doctors, the hospital may rank them according to any rule that depends only on doctors' seniority status, relative qualification rankings, and contractual terms. For instance, it may prefer to assign junior doctors to shifts with senior mentors. Feasible sets of contracts exceeding departmental capacities are ranked below the empty set and ordered among themselves in a rank-based manner.

These preferences are rank-based and hence dense by Proposition~\ref{prop:rank-based-density}. Regardless of how the hospital ranks arrangements involving the same team, from any feasible menu it selects the highest-scoring doctors for each department up to its capacity. Weak substitutes and weak size monotonicity follow immediately.

Suppose the hospital wishes to give junior doctors precedence over senior doctors in one department while retaining the qualification ranking within each category. To incorporate this policy, the hospital can rank acceptable arrangements lexicographically, first comparing the teams in that department according to the modified priority ranking, and then comparing the teams in the other department according to qualification scores. The modified preferences are still rank-based, and choices from feasible menus still satisfy weak substitutes and weak size monotonicity. This change in priorities may affect the DA outcome, but DA remains stable and group strategy-proof. By contrast, changing how the hospital ranks alternative shift assignments for the same team of doctors cannot affect the DA outcome.

By comparison, the conditions of \citet{hatfield_et_al_2021} and \citet{hidden} are less transparent to verify in this example. Checking observable substitutes, observable size monotonicity, and non-manipulability via contractual terms directly requires tracking choices from infeasible menus and accounting for how the hospital ranks alternative shift assignments of the same team. Moreover, as we show in Appendix~\ref{sec:no_size_monotone_completion}, even in this example the hospital's choice rule need not admit a size-monotone substitutable completion. Thus, the existence of such a completion can hinge on features of preferences that are irrelevant to stable and strategy-proof implementation under density.
\end{example}

%%%%%%%%%%%%%%%%%%%%
%%%%%%%%%%%%%%%%%%%% Conclusion 
%%%%%%%%%%%%%%%%%%%%
\section{Conclusion}
\label{sec:conclusion}

We have shown how an attribute-based approach to modeling institutional preferences allows us to obtain simple characterizations of the preferences that guarantee stable outcomes and stable, strategy-proof mechanisms. Central to our approach is density, which formalizes a natural form of coherence in preferences across populations. This cross-population discipline allows us to characterize stable and strategy-proof design entirely in terms of choices from feasible menus. Under density, weak substitutes characterizes the guarantee of stability, while adding weak size monotonicity yields a characterization for stable and strategy-proof design. Deferred acceptance is then the unique stable and strategy-proof mechanism and is group strategy-proof.

Our results allow market designers to focus on how institutions choose among contracts involving distinct applicants, without imposing additional restrictions on choices from infeasible menus, which the deferred acceptance algorithm never encounters. Moreover, existing studies typically establish sufficient conditions for arbitrary applicant populations, since the allocation rules they study are designed to work across populations. Our approach thus simplifies the conditions to be verified without expanding the scope of verification.

By defining institutional preferences over applicants' attributes across populations, our framework is also naturally suited to comparative statics involving market entry and improvements in applicants' attributes while holding institutional preferences fixed. We leave these and other questions in matching theory for future research.

%%%%%%%%%
%%%APPENDIX
%%%%%%%%%
\begin{appendices}

\section{Proofs}
\label{app:proofs}

\subsection{Proof of Theorem \ref{thm:characterization_stable_richness}}

Fix an admissible population $D\in\mathcal D$ and a hospital $h\in H$. Let $D=\{d_1,\ldots,d_n\}$.

\proofstep{Identifying similar doctors.} For each doctor $d\in D$, we will use density to identify $|T|$ doctors who are similar to $d$ in certain admissible populations. These similar doctors will allow us to construct embeddings of $X_h^D$ into feasible sets of contracts involving distinct doctors.

Let $D^{1,0}=D.$ For $j=1,\ldots, |T|$, apply density to $d_1$ in population $D^{1,j-1}$ and identify $d_1^j\in\Theta\setminus D^{1,j-1}$ such that
\[
D^{1,j}=D^{1,j-1}\cup\{d_1^j\}\in\mathcal D
\]
and $d_1^j$ is similar to $d_1$ relative to $D^{1,j-1}$.

Having fixed $|T|$ similar doctors for $d_1$, we proceed iteratively with other doctors. For each $i=2,\ldots,n$, let $D^{i,0}=D^{i-1,|T|}$,
and for each $j=1,\ldots, |T|$, apply density to $d_i$ in $D^{i,j-1}$ and identify $d_i^j\in\Theta\setminus D^{i,j-1}$
such that
\[
D^{i,j}=D^{i,j-1}\cup\{d_i^j\}\in\mathcal D
\]
and $d_i^j$ is similar to $d_i$ relative to $D^{i,j-1}$.

Let $\widehat D=D^{n, |T|}$. For each $d_i\in D$, let $K(d_i)=\{d_i^1,\ldots,d_i^{|T|}\}$ denote the set of all similar doctors of $d_i$ who have been identified.

The following observation will allow us to compare feasible sets after their doctors are replaced by some similar doctors identified above.
\medskip

\noindent
\textbf{Claim 1.}
Let $Y,Z\subseteq X_h^D$ be feasible. Let $S\subseteq \mathsf{d}(Y\cup Z)$, and for each $d\in S$ choose $\kappa(d)\in K(d)$. Let $\widetilde Y$ and $\widetilde Z$ be obtained from $Y$ and $Z$, respectively, by replacing each contract $(d,h,t)$ with $d\in S$ by $(\kappa(d),h,t)$. Then
\[
Y\succ_h Z
\quad\Longleftrightarrow\quad
\widetilde Y\succ_h \widetilde Z.
\]
\begin{proof}
If $S=\varnothing$, the result is immediate. Suppose therefore that $S\neq\varnothing$. Consider the similar doctors used in the replacements, denoted by $S'=\{\kappa(d):d\in S\}$. Among all doctors in $S'$, let $d_i^j\in S'$ be the similar doctor identified last in the construction of $\widehat D$. Note that both $\widetilde Y$ and $\widetilde Z$ are feasible subsets of $X_h^{D^{i,j}}$. 

Let $Y'$ and $Z'$ be obtained from $\widetilde Y$ and $\widetilde Z$, respectively, by replacing every contract involving $d_i^j$ by the corresponding contract involving $d_i$. Since $d_i^j$ was the last-identified similar doctor among those used in the replacements, $Y'$ and $Z'$ are feasible subsets of $X_h^{D^{i,j-1}}$.

Since $d_i^j$ is similar to $d_i$ relative to $D^{i,j-1}$, we have
\[
Y'\succ_h Z'
\quad\Longleftrightarrow\quad
\widetilde Y\succ_h \widetilde Z.
\] 
Continuing similarly by considering the latest-identified similar doctor at each iteration, we eventually transform $\widetilde Y$ and $\widetilde Z$ into $Y$ and $Z$, respectively, which yields the desired result. \end{proof}

\proofstep{Constructing embeddings of $X_h^D$.} We use the similar doctors identified above to construct embeddings of $X_h^D$, that is, one-to-one functions that map each (possibly infeasible) subset of $X_h^D$ to a feasible subset of $X_h^{\widehat D}$ (note that $\widehat D\in\mathcal D$).

Let $F$ denote the set of all functions $f:X_h^D\to X_h^{\widehat D}$ constructed as follows. For each doctor $d\in D$, choose a bijection $\pi_d:T\to K(d),$ and define
\[
f(d,h,t)=(\pi_d(t),h,t)
\]
for every $t\in T$. Thus every $f\in F$ maps the contracts of each doctor to distinct similar doctors. In particular, $f(X_h^D)$ is feasible, and hence $f(Y)$ is feasible for every $Y\subseteq X_h^D$.

\proofstep{Constructing pseudo choice rule $\widehat C_h^D$.} Define the associated pseudo choice rule as follows. For any set of contracts  $Y\subseteq X_h^D$:
\[
\widehat C_h^D(Y)
=
\left\{
x\in Y:
\text{there exists }f\in F
\text{ such that }
f(x)\in C_h(f(Y))
\right\}.
\]

Thus a contract belongs to $\widehat C_h^D(Y)$ if its image is chosen under at least one embedding in $F$.

\medskip

\noindent
\noindent
\textbf{Claim 2.}
If $Y\subseteq X_h^D$ is feasible, then for every $f\in F$, $C_h(f(Y))=f(C_h(Y)).$
In particular, $\widehat C_h^D(Y)=C_h(Y).$

\begin{proof}
Since $Y$ is feasible, it contains at most one contract involving each doctor. Hence, by Claim 1, $f$ preserves the ranking of all subsets of $Y$. Therefore, $C_h(f(Y))=f(C_h(Y))$ for every $f\in F$.

It follows that, for each $x\in Y$,
\[
f(x)\in C_h(f(Y))
\quad\Longleftrightarrow\quad
x\in C_h(Y).
\]
Then, by the definition of $\widehat C_h^D$, $\widehat C_h^D(Y)=C_h(Y).$
\end{proof}

\medskip

\noindent
\textbf{Claim 3.}
$\widehat C_h^D$ satisfies substitutes and IRC.

\begin{proof}
For substitutes, take distinct $x,y\in Y$ and suppose that $x\in\widehat C_h^D(Y).$ By definition, there is some $f\in F$ such that $f(x)\in C_h(f(Y)).$

Since $f$ is one-to-one, $f(Y)\setminus\{f(y)\}=f(Y\setminus\{y\})$. Since $f(Y)$ is feasible and $C_h$ satisfies weak substitutes,
\[
f(x)
\in
C_h(f(Y)\setminus\{f(y)\})
=
C_h(f(Y\setminus\{y\})).
\]
Hence $x\in\widehat C_h^D(Y\setminus\{y\})$, implying that $\widehat C_h^D$ satisfies substitutes.

For IRC, take $x\in Y\setminus\widehat C_h^D(Y)$. By definition of $\widehat C_h^D$, we have $f(x)\notin C_h(f(Y))$ for every $f\in F$. Since $C_h$ satisfies IRC and $f$ is one-to-one,
\[
C_h(f(Y))
=
C_h(f(Y)\setminus\{f(x)\})
=
C_h(f(Y\setminus\{x\}))
\]
for every $f\in F$. Hence, by definition of $\widehat C_h^D$,
$\widehat C_h^D(Y)=\widehat C_h^D(Y\setminus\{x\})$.
\end{proof}

\medskip

\noindent
\textbf{Claim 4.}
Let $Y\subseteq X_h^D$, and let $W\subseteq Y$ be feasible. If $C_h(f(Y))=f(W)$ for each $f\in F$, then $W=C_h(Y).$

\begin{proof}
Let $Z=C_h(Y)$, which is feasible by definition, and suppose towards a contradiction that $Z\neq W.$ Since $Z$ is chosen from $Y$, $Z\succ_h W$.

Take any $f\in F$. Since $Z\neq W$ and $f$ is one-to-one, $f(Z)\neq f(W)$. Since $C_h(f(Y))=f(W)$ by assumption, we have $f(W)\succ_h f(Z)$.

We now construct another function $f'\in F$. For each doctor $d$ such that $Z$ and $W$ contain distinct contracts involving $d$, say
$z_d=(d,h,t)\in Z$ and $w_d=(d,h,t')\in W$, let
\[
f'(z_d)=(\pi_d(t'),h,t)
\qquad\text{and}\qquad
f'(w_d)=(\pi_d(t),h,t').
\]
For every other contract $x\in X_h^D$, let $f'(x)=f(x)$. That is, $f'$ is obtained from $f$ by transposing $\pi_d(t)$ and $\pi_d(t')$ for each such doctor $d$.

By construction, $f(Z)$ and $f'(W)$ are obtained from $Z$ and $W$, respectively, by replacing each doctor appearing in both sets by the same similar doctor, while doctors appearing in only one of the two sets are also replaced by similar doctors. Hence, by Claim 1 and $Z\succ_h W$, $f(Z)\succ_h f'(W).$

Since $f'\in F$, the hypothesis of the claim also gives $C_h(f'(Y))=f'(W)$ and therefore $f'(W)\succ_h f'(Z).$

Likewise, by construction, $f'(Z)$ and $f(W)$ are obtained from $Z$ and $W$, respectively, by replacing each doctor appearing in both sets by the same similar doctor, while doctors appearing in only one of the two sets are also replaced by similar doctors. Hence, by Claim 1 and $Z\succ_h W$, $f'(Z)\succ_h f(W).$

Combining the four comparisons, we have
\[
f(W)
\succ_h
f(Z)
\succ_h
f'(W)
\succ_h
f'(Z)
\succ_h
f(W),
\]
a contradiction. Hence $W=C_h(Y).$
\end{proof}

\medskip

\noindent
\textbf{Claim 5.}
$\widehat C_h^D$ is a completion of $C_h$: if $Y\subseteq X_h^D$ and $\widehat C_h^D(Y)$ is feasible, then $\widehat C_h^D(Y)=C_h(Y)$.

\begin{proof}
Let $Y\subseteq X_h^D$ be such that $W=\widehat C_h^D(Y)$ is feasible. We show that $W=C_h(Y)$.

Take any $f\in F$. Since $f$ is one-to-one, $f(Y)$ is the disjoint union of $f(W)$ and $f(Y\setminus W)$. By definition of $W$, if $x\in Y\setminus W$, then $f(x)\notin C_h(f(Y)),$ and therefore $f(Y\setminus W)\cap C_h(f(Y))=\varnothing$. Hence, by IRC, all contracts in $f(Y\setminus W)$ can be removed without changing choice:
\[
C_h(f(Y))=C_h(f(W)).
\]
Since $W$ is feasible, Claim 2 gives $C_h(f(W))=f(C_h(W)).$ Therefore, $C_h(f(Y))=f(C_h(W))$ for every $f\in F$. Then by Claim 4, $C_h(W)=C_h(Y).$

Finally, since $C_h(f(Y))=f(C_h(W))$
for every $f\in F$, by the definition of $\widehat C_h^D$ we have $W=C_h(W)$. Hence $W=C_h(Y)$.
\end{proof}

\medskip

\proofstep{Concluding the proof.} By Claims~3 and~5, $\widehat C_h^D$ is a substitutable completion of $C_h$ on $X_h^D$. A choice rule that admits a substitutable completion satisfies observable substitutes \citep[Lemma~1]{zhang2016}; see also \citet[Online Appendix, Claim~D.1]{hatfield_et_al_2021}. Since $D$ and $h$ were arbitrary, every hospital's choice rule satisfies observable substitutes in every problem $(D, \bm{R})$ with $D \in \DD$. Moreover, because hospital choice is induced by preferences over feasible sets, IRC is automatically satisfied. By \citet[Theorem~6]{hatfield_et_al_2021}, the cumulative offer mechanism therefore yields a stable outcome in every problem $(D,\bm R)$.\footnote{\citet{hatfield_et_al_2021} formulate the cumulative offer process sequentially, with one offer made at each step according to a prespecified ordering of contracts. Under observable substitutes, the argument in the proof of their Proposition~3 (Appendix~B.6) implies order independence, while their Proposition~A.1 establishes equivalence with deferred acceptance. Hence the two formulations are outcome-equivalent under density and weak substitutes. See also \citet{hirata_kasuya_2014} for an earlier order-independence result under bilateral substitutes.} Moreover, by \citet[Proposition~A.1]{hatfield_et_al_2021}, under observable substitutes and IRC the cumulative offer and deferred acceptance mechanisms have the same outcome. Hence both mechanisms yield the same stable outcome in every problem $(D,\bm R)$. In particular, a stable outcome exists.\qed

\subsection{Proof of Proposition~\ref{prop:feasible-menus}}

Let $\mathcal{P}$ be a condition implied by substitutes, and suppose that $\mathcal{P}$ restricts only choices from feasible menus. We construct preferences satisfying $\mathcal{P}$ and a problem with no stable outcome. Our argument builds on the counterexample of \citet{hatfield2008matching}, which shows that weak substitutes does not guarantee the existence of stable outcomes in the fixed-population model.\footnote{It is Example 2 in the online appendix of \citet{hatfield2008matching}.}

Fix $\{d_1,d_2,d_3\}\in\DD$, distinct $h,h'\in H$, and distinct $t,t^*\in T$, and write
\begin{gather*}
x=(d_1,h,t),\quad x'=(d_1,h',t),\\
y=(d_2,h,t),\quad y^*=(d_2,h,t^*),\\
z=(d_3,h,t),\quad z^*=(d_3,h,t^*),
\quad z'=(d_3,h',t).
\end{gather*}
Consider the problem with $D=\{d_1,d_2,d_3\}$ and the following preferences:
\begin{gather*}
\{x,y,z\}\succ_h\{y^*\}\succ_h\{z^*\}
\succ_h\{x,z\}\succ_h\{y,z\}
\succ_h\{x,y\}\succ_h\{x\}\\
\succ_h\{z\}\succ_h\{y\}\succ_h\varnothing,\\
\{z'\}\succ_{h'}\{x'\}\succ_{h'}\varnothing,
\end{gather*}
\[
\{x'\}\,P_{d_1}\,\{x\},\qquad
\{y\}\,P_{d_2}\,\{y^*\},\qquad
\{z^*\}\,P_{d_3}\,\{z\}\,P_{d_3}\,\{z'\}.
\]
Every hospital other than $h$ and $h'$ finds every nonempty set unacceptable, and all other feasible sets and contracts are unacceptable to the respective hospitals and doctors.\footnote{Each hospital ranks the listed sets as shown, followed by $\varnothing$, and then all remaining feasible sets in $\mathcal{X}_h$ according to a fixed linear order.}

We show that this problem has no stable outcome. Suppose $Y$ is stable. By individual rationality, $Y_h$ is one of the sets listed above $\varnothing$ in $\succ_h$. Since the only sets $h$ ranks above $\{z^*\}$ are $\{x,y,z\}$ and $\{y^*\}$, we have $C_h(Y_h\cup\{z^*\})=\{z^*\}$ whenever $Y_h\neq\{x,y,z\}$ and $y^*\notin Y_h$. Since $z^*$ is $d_3$'s top choice, $\{z^*\}$ then blocks $Y$ unless $z^*\in Y$. Hence $Y_h$ is $\{z^*\}$, $\{x,y,z\}$, or $\{y^*\}$. If $Y_h=\{z^*\}$, then $d_2$ is unmatched and $C_h(\{z^*,y^*\})=\{y^*\}$,
so $\{y^*\}$ blocks $Y$. If $Y_h=\{x,y,z\}$, then $h'$ holds nothing, so $\{x'\}$ blocks $Y$. If $Y_h=\{y^*\}$, then $\{x,y,z\}$ blocks $Y$ at $h$ unless $d_1$ holds $x'$; in that case $h'$ holds $\{x'\}$, so $d_3$ is unmatched and $\{z'\}$ blocks $Y$ at $h'$.

It remains to show that each hospital's preferences satisfy $\mathcal{P}$. The preferences of all hospitals other than $h$ are substitutable, so they satisfy $\mathcal{P}$. Let $\succ'_h$ be obtained from $\succ_h$ by moving $\{x,y,z\}$ immediately below $\{z^*\}$. Its choice from any menu $Y$ is $\{y^*\}$ if $y^*\in Y$, otherwise $\{z^*\}$ if $z^*\in Y$, and otherwise $Y\cap\{x,y,z\}$. This choice rule satisfies substitutes, since it prioritizes $y^*$, then $z^*$, and otherwise chooses all available contracts from $\{x,y,z\}$. Hence $\succ'_h$ satisfies $\mathcal{P}$.

Moreover, $\succ_h$ and $\succ'_h$ differ only in the comparisons of $\{x,y,z\}$ with $\{y^*\}$ and $\{z^*\}$. No feasible menu contains $x,y,z$ together with $y^*$ or $z^*$, since this would involve two contracts with the same doctor. Hence $\succ_h$ and $\succ'_h$ induce the same choice from every feasible menu. Since $\mathcal{P}$ restricts only choices from feasible menus, $\succ_h$ satisfies $\mathcal{P}$. \qed

\subsection{Proof of Theorem \ref{thm:characterization_stable_strategy_proof_richness}}

The proof uses the embeddings constructed in the proof of Theorem~\ref{thm:characterization_stable_richness}, but fixes a single embedding for each hospital rather than combining choices across embeddings. The resulting pseudo choice rule inherits both substitutes and size monotonicity from choices on feasible menus.

Suppose that each hospital $h$ has dense preferences satisfying weak substitutes and weak size monotonicity, and let $C_h$ be the induced choice rule.

Fix $D\in\DD$. For each hospital $h$, choose a single embedding $f_h$ from the construction in the proof of Theorem~\ref{thm:characterization_stable_richness}.
For each $Y\subseteq X_h^D$, let
\[
\widetilde C_h(Y)=\{x\in Y \ | \ f_h(x)\in C_h(f_h(Y))\}.
\]

\begin{lemma}
\label{lem:single_embedding}
For each hospital $h$, $\widetilde C_h$ satisfies IRC, substitutes, and size monotonicity. Moreover, $\widetilde C_h(Y)=C_h(Y)$ for every feasible $Y\subseteq X_h^D$.
\end{lemma}

\begin{proof}
Write $f=f_h$, and recall that $f$ is one-to-one and $f(Y)$ is feasible for every $Y\subseteq X_h^D$.

To establish substitutes, let $x\in\widetilde C_h(Y)$ and $y\in Y\setminus\{x\}$. By weak substitutes of $C_h$, $f(x)\in C_h(f(Y)\setminus\{f(y)\})=C_h(f(Y\setminus\{y\}))$, so $x\in\widetilde C_h(Y\setminus\{y\})$. For IRC, if $x\in Y\setminus\widetilde C_h(Y)$, then $f(x)\notin C_h(f(Y))$. By IRC of $C_h$, $C_h(f(Y\setminus\{x\}))=C_h(f(Y))$, and hence $\widetilde C_h(Y\setminus\{x\})=\widetilde C_h(Y)$.

If $Y$ is feasible, Claim~2 in the proof of Theorem~\ref{thm:characterization_stable_richness} gives $C_h(f(Y))=f(C_h(Y))$, so $\widetilde C_h(Y)=C_h(Y)$.

Finally, if $Y\subseteq Z$, then $f(Y)\subseteq f(Z)$ are feasible, and weak size monotonicity of $C_h$ gives
\[
|\widetilde C_h(Y)|=|C_h(f(Y))|\leq|C_h(f(Z))|=|\widetilde C_h(Z)|.
\]
Thus $\widetilde C_h$ satisfies size monotonicity.
\end{proof}

By Theorem~\ref{thm:characterization_stable_richness}, the DA mechanism coincides with the CO mechanism and is stable.

\proofstep{Group strategy-proofness.} By Lemma~\ref{lem:single_embedding}, each $C_h$ agrees on feasible menus with $\widetilde C_h$, which satisfies substitutes and size monotonicity. Hence each $C_h$ is DA-strategy-proof in the sense of \citet{ravi_isomorphism}. By his Theorem~5, the DA mechanism is group strategy-proof on problems with population $D$. Since $D$ was arbitrary, the DA mechanism is group strategy-proof, and hence strategy-proof.

\proofstep{Uniqueness.} Let $\varphi$ be a stable and strategy-proof mechanism, and fix $D\in\DD$. Restricted to markets with population $D$, $\varphi$ and the CO mechanism are mechanisms in the fixed-population model of \citet{hatfield_et_al_2021} with contracts $X^D$ and the choice rules $C_h$, which satisfy observable substitutes (as shown in the proof of Theorem~\ref{thm:characterization_stable_richness}) and IRC. By \citet[Theorem~1b]{hatfield_et_al_2021}, $\varphi(D,\bm R)$ is the CO outcome, and hence the DA outcome, for every $\bm R$.\qed

\subsection{Proofs of Theorems \ref{thm:necessity_stability} and \ref{thm:necessity_stable_strategy_proof}}
\label{app:necessity}

To show that a condition sufficient for existence is necessary in the maximal-domain sense, it suffices to show that if one hospital's preferences violate the condition, then there exists a market where all other hospitals' preferences satisfy the condition, yet existence fails. Unlike in the fixed-population model, the preferences of the auxiliary hospitals must be defined across all admissible populations and be dense. The following lemma constructs such preferences using the dense preferences of the hospital violating the condition.

\begin{lemma}
\label{lem:auxiliary_preferences}
Fix $\Theta, \DD, T,$ and distinct hospitals $h$ and $g$.
Suppose $\succ_h$ is a dense preference relation on $\XX_h$.

\begin{itemize}
\item[{\bf (a)}] Given $D \in \DD$ with $|D| > 1$, let $d_1$ and $d_2$ be two distinct doctors in $D$, and let $t \in T$.
It is possible to construct dense unit-demand preferences $\succ_g$ on $\XX_g$ such that
$\{(d_1,g,t)\}\succ_g\{(d_2,g,t)\}\succ_g\varnothing$.

\item[{\bf (b)}] Given $D \in \DD$ with $|D| > 2$, 
let $d_1, d_2, d_3$ be three distinct doctors in $D$, and suppose $|T| > 1$.
There exist distinct $t, t'\in T$ such that 
it is possible to construct dense unit-demand preferences $\succ_g$ on $\XX_g$ 
satisfying $\{(d_1,g,t)\} \succ_g \{(d_2,g,t)\} \succ_g \{(d_3,g,t')\}\succ_g\varnothing$.

\item[{\bf (c)}] It is possible to construct dense unit-demand preferences $\succ_g$ on $\XX_g$
that rank $\varnothing$ above all other feasible sets.
\end{itemize}
\end{lemma}

{\em Proof.}
For a set $A$ of contracts involving $g$, let $A^h$ denote the corresponding set obtained by replacing $g$ with $h$ in every contract.

For each $D \in \DD$, let $\succ_g$ rank elements of $\XX_g^D$ such that all singletons, and only singletons, are ranked above $\varnothing$, and for the remaining feasible sets, those with lower cardinality are ranked above those with higher cardinality. For any two feasible $Y, Z \in \XX_g^D$ with $|Y|=|Z| \ge 2$, let $Y \succ_g Z$ if and only if $Y^h\succ_h Z^h$. 

We construct below how $\succ_g$ ranks singletons in $\XX_g^D$ for each $D \in \DD$.

For any contract $x$, let $\mathsf{t}(x)$ denote its contractual term. Fix an arbitrary linear order $\rhd$ on $T$. For any two contracts $y$ and $z$ with $\mathsf{t}(y)\neq\mathsf{t}(z)$, let $\succ_g$ rank $\{y\}$ above $\{z\}$ if and only if $\mathsf{t}(y)\rhd\mathsf{t}(z)$.

For Part (a): If $\{(d_1,h,t)\} \succ_h \{(d_2,h,t)\}$, then for each contractual term $s \in T$, let $\succ_g$ rank singleton contracts featuring term $s$ exactly as $\succ_h$ ranks the corresponding singletons. If, on the other hand, $\{(d_2,h,t)\} \succ_h \{(d_1,h,t)\}$, then for each contractual term $s \in T$, let $\succ_g$ rank singleton contracts featuring term $s$ in the opposite order of how $\succ_h$ ranks the corresponding singletons.

For Part (b): For the three-doctor construction, let $t$ and $t'$ be distinct terms in $T$ such that $t \rhd t'$. For each contractual term $s \in T$, let $\succ_g$ rank singleton contracts featuring term $s$ like in the construction in Part (a) above. Hence $\{(d_1,g,t)\}\succ_g\{(d_2,g,t)\}\succ_g\{(d_3,g,t')\}\succ_g\varnothing$.

For Part (c): move $\varnothing$ to the top of either construction above.

In each case, only singletons can be chosen, so $\succ_g$ is unit-demand. To see that $\succ_g$ is dense, take $D\in\DD$ and $d\in D$, and let $d'$ be similar to $d$ relative to $D$ for $\succ_h$. Replacing $d$ with $d'$ changes neither the cardinality of a feasible set nor the terms of its contracts, and it preserves every comparison made by $\succ_h$. Hence it preserves every comparison made by $\succ_g$, so $d'$ is similar to $d$ relative to $D$ for $\succ_g$.\qed

\subsubsection{Proof of Theorem \ref{thm:necessity_stability}}
\label{sec:necessity_stability}

Suppose $\succ_h$ is dense, yet fails weak substitutes. Then there must be a $D \in \DD$, a set $Y \in \XX_h^D$, and distinct contracts $x$ and $y$ in $Y$ such that $x \in C_h(Y)$ and $x \notin  C_h(Y \setminus \{y\})$. For any such $C_h$, the proof of Proposition 1 in the supplementary appendix of \cite{hatfield2008matching} presents a finite-population market $(D, \bm{R})$, where another hospital, say $g$, has unit-demand, is endowed with preferences to rank two specific singletons in a particular way, and no stable outcome exists.

By part (a) of Lemma~\ref{lem:auxiliary_preferences}, this auxiliary hospital $g$ can be endowed with dense, unit-demand preferences on $\XX_g$, the domain defined for $\Theta,\mathcal D,T$, while satisfying the required ranking of those two singletons.  By part (c) of the same lemma, every remaining hospital can be endowed with dense, unit-demand preferences which top-rank $\varnothing$. This embeds the aforementioned counterexample of \cite{hatfield2008matching} into our environment of dense preferences, and therefore completes the argument.\qed

\subsubsection{Proof of Theorem \ref{thm:necessity_stable_strategy_proof}}
\label{sec:necessity_stable_strategy_proof}

Suppose $\succ_h$ is dense, yet fails weak substitutes. Theorem \ref{thm:necessity_stability} provides dense, unit-demand preferences for the remaining hospitals, and a market $(D, \bm{R})$ with no stable outcome. Hence no stable and strategy-proof mechanism exists.

Suppose $\succ_h$ is dense, satisfies weak substitutes, but violates weak size monotonicity. The proof of Theorem~\ref{thm:characterization_stable_richness} shows that $\succ_h$ satisfies observable substitutes. The preferences $\succ_h$ satisfy \emph{observable size monotonicity} \citep{hatfield_et_al_2021} if for each $D\in\DD$, each observable offer process $(x_1,\dots,x_M)$ for $h$ in $X_h^D$, and each $m\in\{2,\dots,M\}$,
\[
|C_h(\{x_1,\dots,x_{m-1}\})|
\leq
|C_h(\{x_1,\dots,x_m\})|.
\]
Since every ordering of a feasible menu is an observable offer process, observable size monotonicity implies weak size monotonicity. Hence $\succ_h$ violates observable size monotonicity.

For any such $\succ_h$, the proof of \citet[Theorem~2]{hatfield_et_al_2021}  
constructs an auxiliary unit-demand hospital $g\neq h$ which is required to have a specific ranking of three contracts involving three distinct doctors. Part (b) of Lemma~\ref{lem:auxiliary_preferences} ensures that $g$ can be endowed with dense, unit-demand preferences on $\XX_g$, the domain defined for $\Theta, \mathcal D,T$, while satisfying the required ranking of those three contracts. By part (c) of the same lemma, every remaining hospital can be endowed with dense, unit-demand preferences which top-rank $\varnothing$. This embeds the aforementioned counterexample of \cite{hatfield_et_al_2021} into our environment of dense preferences, and therefore completes the argument.\qed

\subsection{Proof of Proposition~\ref{prop:extension}}
\label{sec:extension}

Let $D^0=\{1,\dots,n\}$, and let $\Theta=D^0\times[0,1]$, identifying each $i\in D^0$ with $(i,0)$. Let $\DD$ consist of all finite subsets of $\Theta$. We call $(i,\alpha)$ a \emph{type-$i$ doctor}. Define the projection $\pi$ by $\pi((i,\alpha),h,t)=(i,h,t)$, and write $\pi(Y)=\{\pi(y):y\in Y\}$ for any set of contracts $Y$.

A feasible set $Y$ is \emph{clean} if, for each $i\in D^0$, at most one contract in $Y$ involves a type-$i$ doctor. Thus, $\pi(Y)$ is feasible whenever $Y$ is clean.

Fix a linear order $\prec$ on $D^0\times T$, and order contracts by $((i,\alpha),h,t)\lhd((j,\beta),h,s)$ if $(i,t)\prec(j,s)$, or if $(i,t)=(j,s)$ and $\alpha<\beta$. We compare finite sets of contracts lexicographically: list the contracts in each set in $\lhd$-increasing order and rank higher the set with the $\lhd$-smaller contract at the first position where the lists differ. If one list is a proper initial segment of the other, the shorter list is ranked higher.

We define $\widetilde\succ_h$ by ranking every clean set above every set that is not clean. Among clean sets with different projections, preferences follow $\succ^0$ over their projections. Distinct clean sets with the same projection, as well as sets that are not clean, are ranked lexicographically. This defines a linear order on feasible sets. Every feasible subset of $X^0$ is clean and coincides with its projection, so $\widetilde\succ_h$ agrees with $\succ^0$ on the original population.

It remains to show that $\widetilde\succ_h$ is dense. Fix $D\in\DD$ and $d=(i,\alpha)\in D$. Since $D$ is finite, there exists $\alpha'\in[0,1]$ such that $d'=(i,\alpha')\notin D$ and, for every $(i,\beta)\in D$ with $\beta\neq\alpha$, $\alpha<\beta$ if and only if $\alpha'<\beta$. Replacing $d$ with $d'$ in any feasible subset of $X_h^D$ preserves whether the set is clean, its projection, and the $\lhd$-order between any two contracts in $X_h^D$. Hence, every preference comparison between feasible subsets of $X_h^D$ is preserved under this replacement. Thus, $d'$ is similar to $d$ relative to $D$, and $\widetilde\succ_h$ is dense.\qed

\subsection{Proof of Corollary~\ref{cor:equivalences}}

Under density, weak substitutes implies substitutable completability, which in turn implies observable substitutes, as established in the proof of Theorem~\ref{thm:characterization_stable_richness}. Finally, since every ordering of a feasible menu is an observable offer process, observable substitutes implies weak substitutes. \qed

\subsection{Proof of Proposition~\ref{prop:completion_representation}}

Let $C^0$ be the choice rule induced by $\succ^0$. If $\succ^0$ admits a dense extension satisfying weak substitutes, then by Corollary~\ref{cor:equivalences}, $C^0$ admits a substitutable completion.

Conversely, suppose that $C^0$ admits a substitutable completion $\widehat C$. The idea is to introduce additional doctors so that sets of contracts that are infeasible in the original population can be represented by feasible sets in a larger population. We first extend $\succ^0$ to all subsets of $X^0$ in a way that rationalizes $\widehat C$, and then use these preferences to construct a dense extension satisfying weak substitutes.

\proofstep{Rationalizing the completion.} For any two distinct subsets $Y$ and $Z$ of $X^0$, write $Y\succ_R Z$ if $\widehat C(Y\cup Z)=Y$. To see that $\succ_R$ is transitive, suppose that $Y\succ_R Z$ and $Z\succ_R W$. By substitutes,
\[
\widehat C(Y\cup Z\cup W)
\subseteq Y\cup\widehat C(Z\cup W)=Y\cup Z.
\]
By IRC, it follows that $\widehat C(Y\cup Z\cup W)=\widehat C(Y\cup Z)=Y$, and hence $\widehat C(Y\cup W)=Y$. Moreover, $Y\neq W$, since otherwise we would have both $Y\succ_R Z$ and $Z\succ_R Y$. Thus $Y\succ_R W$.

If $Y$ and $Z$ are feasible and $Y\succ_R Z$, then, by the definition of a substitutable completion, $C^0(Y\cup Z)=Y$, so $Y\succ^0 Z$. It follows that $\succ_R\,\cup\,\succ^0$ is acyclic. Indeed, since $\succ_R$ is transitive and irreflexive, any cycle must involve $\succ^0$. By transitivity of $\succ_R$, we can reduce any such cycle to one involving only feasible sets. Since every comparison under $\succ_R$ between two feasible sets is also a comparison under $\succ^0$, this contradicts the transitivity of $\succ^0$. Let $\succ^*$ be a linear order on $2^{X^0}$ extending both relations.

To see that $\succ^*$ rationalizes $\widehat C$, fix $Y\subseteq X^0$ and let $A=\widehat C(Y)$. For every $Z\subseteq Y$ distinct from $A$, IRC implies $\widehat C(A\cup Z)=A$, so $A\succ_R Z$ and hence $A\succ^* Z$.

\proofstep{Constructing a dense extension satisfying weak substitutes.} As in the proof of Proposition~\ref{prop:extension}, let $\Theta=D^0\times[0,1]$, identifying each original doctor $i\in D^0$ with $(i,0)$, and let $\DD$ consist of all finite subsets of $\Theta$. Define the projection $\pi$ by
\[
\pi((i,\alpha),h,t)=(i,h,t),
\]
and write $\pi(Y)=\{\pi(y):y\in Y\}$ for any set of contracts $Y$. We use the same ordering of contracts and lexicographic ranking of sets as in that proof.

We construct $\succ_h$ so that the hospital never chooses two contracts with the same projection. Specifically, every feasible set $Y$ satisfying $|\pi(Y)|=|Y|$ is preferred to every feasible set not satisfying this equality. Among sets satisfying the equality, preferences follow $\succ^*$ over their projections, with ties broken lexicographically. All remaining feasible sets are ranked lexicographically.

Since every feasible set involving only original doctors is identified with its projection, $\succ_h$ extends $\succ^0$. Density follows by the same argument as in the proof of Proposition~\ref{prop:extension}: replacing a doctor with one having the same first coordinate and the same relative position in the ordering of second coordinates preserves projections, cardinalities, and lexicographic comparisons, and hence all preference comparisons.

It remains to show that $\succ_h$ satisfies weak substitutes. Let $C_h$ be the choice rule induced by $\succ_h$. For any feasible menu $Y$, every subset of $\pi(Y)$ is the projection of some $Z\subseteq Y$ satisfying $|\pi(Z)|=|Z|$. Since $\succ^*$ rationalizes $\widehat C$, we have $\pi(C_h(Y))=\widehat C(\pi(Y))$. Moreover, for each $z\in\widehat C(\pi(Y))$, the hospital chooses the $\lhd$-smallest contract in $Y$ with projection $z$.

Now take any $Z\subseteq Y$ and any $x\in C_h(Y)\cap Z$. Since $\widehat C$ satisfies substitutes, $\pi(x)\in\widehat C(\pi(Z))$. Moreover, since $x$ is the $\lhd$-smallest contract in $Y$ with projection $\pi(x)$, it is also the $\lhd$-smallest such contract in $Z$. Hence $x\in C_h(Z)$, establishing weak substitutes.
\qed

%%%%%%%%
%%%%%%%% CHOICE RULES AS PRIMITIVES
%%%%%%%%
\section{Choice Rules as Primitives}
\label{app:choice}

In the main text, each hospital's primitive is a preference relation. In some applications, notably in centralized market design, the primitive
description of an institution is instead a choice rule, which typically satisfies IRC but need not be rationalizable by a preference relation.
This appendix shows how our results extend to that case.

We call $(\Theta,\DD,H,T,(C_h)_{h\in H})$ an \textbf{environment with choice rules} and assume throughout that each choice rule satisfies IRC.
Density of a choice rule is defined in Definition~\ref{def:choice_density}. The conditions on preferences studied in Section~\ref{main_results}, as well as observable substitutes and substitutable completability, apply directly to choice rules. By Lemma~\ref{lem:replacement}, the environments of the main text, where hospitals' preference relations are primitive, are special cases.

Most of our results extend to environments with choice rules as primitives. There are two qualifications. First, the equivalence between weak substitutes and observable substitutes continues to hold under density and IRC, but substitutable completability need not follow (Example~\ref{exC:no_completion}). Second, the necessity results construct dense preferences for other hospitals using the dense preferences of the hospital that violates the relevant condition. When choice rules are primitives, we instead assume that at least one dense preference relation exists.

\subsection{Revisiting Theorems \ref{thm:characterization_stable_richness} and \ref{thm:necessity_stability}}

\begin{theoremC}
\label{thmC:stability}
Let $(\Theta,\DD,H,T,(C_h)_{h\in H})$ be an environment with choice rules in which each $C_h$ is dense and satisfies IRC and weak substitutes.
Then each $C_h$ satisfies observable substitutes. Consequently, for each market $(D,\bm R)$ a stable outcome exists. Moreover, the DA mechanism
coincides with the CO mechanism and is stable.
\end{theoremC}

\begin{proof}
Fix a hospital $h$ with a dense choice rule $C_h$ and an admissible population $D=\{d_1,\ldots,d_n\}$. As in the proof of Theorem~\ref{thm:characterization_stable_richness}, we use density to construct an enlarged admissible population containing $|T|$ distinct similar doctors for each $d_i\in D$. More precisely, set $D^{1, 0} =D$ and
$D^{i, 0} = D^{i-1, |T|}$ for $i=2, \ldots, n$. For each $i = 1, \ldots, n$ and $j = 1, \ldots, |T|$, fix $d_i^j$ such that $d_i^j\notin D^{i,j-1}$, $D^{i,j}=D^{i,j-1}\cup\{d_i^j\}\in\DD$, and $C_h(Y_{d_i\to d_i^j})=C_h(Y)_{d_i\to d_i^j}$ for every feasible $Y\subseteq X_h^{D^{i,j-1}}$. Let $K(d_i)=\{d_i^1,\ldots,d_i^{|T|}\}$.

We first establish the choice-rule counterpart of Claim~1 in the proof of Theorem~\ref{thm:characterization_stable_richness}
for feasible menus. Let $Y\subseteq X_h^D$ be feasible, let $S\subseteq D$, and let $\kappa$ assign to each $d\in S$ a doctor $\kappa(d)\in K(d)$. Let $\kappa(Y)$ be obtained from $Y$ by replacing each $d\in S$ with $\kappa(d)$ in her contract, if any. Then
$C_h(\kappa(Y))=\kappa(C_h(Y))$.

To see this, proceed by induction on $|S|$, the case $S=\varnothing$ being immediate. Let $d_i^j$ be the last-identified doctor among $\kappa(d)$, $d\in S$, and let $\kappa'$ be the restriction of $\kappa$ to $S\setminus\{d_i\}$. Setting $Y'=\kappa'(Y)$, we obtain a feasible menu $Y'\subseteq X_h^{D^{i,j-1}}$ with $\kappa(Y)=Y'_{d_i\to d_i^j}$. By density and the induction hypothesis, $C_h(\kappa(Y))=C_h(Y')_{d_i\to d_i^j}=\kappa'(C_h(Y))_{d_i\to d_i^j}=\kappa(C_h(Y))$.

Consider an observable offer process $(z_1,\ldots,z_M)$ for $h$ in $X_h^D$, and let $A^m=\{z_1,\ldots,z_m\}$, with $A^0=\varnothing$. Define $H_0=\varnothing$ and $H_m=C_h(H_{m-1}\cup\{z_m\})$ recursively. We will show that $C_h(A^m)=H_m$ for every $m$. This implies observable substitutes, since a contract that is not in $H_{m-1}$ cannot enter $H_m$ unless it is the new offer $z_m$.

The difficulty is that $A^m$ may be infeasible, so weak substitutes cannot be applied directly. Our approach is to replace each doctor's earlier offers with contracts involving distinct similar doctors, making the cumulative menu feasible. We then show that restoring the original offers cannot change the hospital's choice.

We use the following consequence of IRC and weak substitutes. If $V=C_h(Y)$, $F\subseteq Y$, and $V\cup F$ is feasible, then $V\cap F\subseteq C_h(F)$. Indeed, IRC gives $C_h(V\cup F)=V$, and weak substitutes implies that contracts in $V\cap F$ remain chosen when the other contracts are removed from this feasible menu.

We proceed by induction on $m$. The claim is immediate for $m=0$. Fix $m\geq1$ and suppose it holds for all earlier steps. By observability, $\mathsf{d}(z_j)\notin\mathsf{d}(C_h(A^{j-1}))=\mathsf{d}(H_{j-1})$ for every $j\leq m$, so each $H_{j-1}\cup\{z_j\}$ is feasible.

For each doctor $d\in\mathsf{d}(A^m)$, let $\ell_d$ be her last offer among $z_1,\ldots,z_m$. Let $L$ be the set of these last offers and $R=A^m\setminus L$ the set of earlier offers, i.e., offers followed by another offer from the same doctor. By observability and the induction hypothesis, whenever a doctor makes another offer, none of her previous contracts belongs to the current recursive holdings. Thus every contract in $R$ is rejected at some step of the recursive procedure and never subsequently belongs to $H_j$. In particular, $H_m\subseteq L$.

Each doctor has at most $|T|-1$ contracts in $R$. For each $r=(d,h,t)\in R$, choose a distinct doctor $c(r)\in K(d)$ and let $g(r)=(c(r),h,t)$, while $g$ leaves contracts in $L$ unchanged. The resulting menu $g(A^m)$ is feasible. 
Moreover, for every feasible $Y\subseteq A^m$, the replacement property established above gives $C_h(g(Y))=g(C_h(Y))$.

We first establish that $C_h(g(A^m))=H_m$. Indeed, we can show by induction on $j$ that $C_h(g(A^j))=g(H_j)$ for every $j\leq m$. Since $g(A^j)$ is feasible, the observation above implies that any contract chosen from $g(A^j)$ other than $g(z_j)$ must belong to $C_h(g(A^{j-1}))=g(H_{j-1})$. By IRC and the replacement property established above,
\[
C_h(g(A^j))=C_h(g(H_{j-1}\cup\{z_j\}))=g(H_j),
\]
where the second equality uses feasibility of $H_{j-1}\cup\{z_j\}$. Since $H_m\subseteq L$ and $g$ leaves contracts in $L$ unchanged, we obtain $C_h(g(A^m))=H_m$.

It remains to show that adding the contracts in $R$ does not change this choice. Let $U=A^m\cup g(A^m)$ and $V=C_h(U)$. We show that $V$ cannot contain any contract in $R$.

Suppose otherwise. Among the contracts in $V\cap R$, choose one, denoted by $r$, that was rejected earliest in the recursive procedure, say at step $k$. At that step, $r$ was available but rejected, so $r\in H_{k-1}\cup\{z_k\}$ and $r\notin H_k$. Since $H_{k-1}\cup\{z_k\}$ is feasible, the doctor involved in $r$ has no contract in $H_k$. Thus $H_k\cup\{r\}$ is feasible, and IRC gives $C_h(H_k\cup\{r\})=H_k$. 
Replacing only the contracts in $H_k\cap R$ with contracts involving their assigned similar doctors, while leaving $r$ unchanged, the replacement property gives
\[
C_h(g(H_k)\cup\{r\})=g(H_k).
\]
Thus, even after the replacements, the hospital rejects $r$ when it is offered alongside the contracts held at step $k$.

We now use the fact that $r$ was the earliest-rejected contract in $V\cap R$. We claim that $V\cup g(H_k)$ is feasible. There is no conflict involving the similar doctors, since each has only one contract in $U$. Consider an original doctor whose contract belongs to $g(H_k)$. Her contract must be her last offer, since all earlier offers were replaced. If $V$ contained another contract involving her, that contract would be an earlier offer, rejected before her last offer was made and therefore strictly before step $k$. But this would contradict our choice of $r$. Hence $V\cup g(H_k)$ is feasible.

Since $r\in V$, the set $V\cup g(H_k)\cup\{r\}$ is also feasible. Applying the observation above with $Y=U$ and $F=g(H_k)\cup\{r\}$, we obtain $r\in C_h(g(H_k)\cup\{r\})$, contradicting the equality established above. Therefore $V\cap R=\varnothing$.

It follows that $V\subseteq g(A^m)\subseteq U$. IRC gives $V=C_h(g(A^m))=H_m$. Since $H_m\subseteq A^m\subseteq U$, IRC also gives $C_h(A^m)=H_m$, completing the induction.

Thus $C_h$ satisfies observable substitutes. The remaining conclusions follow from \citet[Theorem~6 and Proposition~A.1]{hatfield_et_al_2021}, as in the proof of Theorem~\ref{thm:characterization_stable_richness}.
\end{proof}

\bigskip

Conversely, since every ordering of a feasible menu is an observable offer process, observable substitutes implies weak substitutes. Thus, weak substitutes and observable substitutes are equivalent for dense choice rules satisfying IRC. However, 
dense choice rules satisfying IRC and weak substitutes need not admit a substitutable completion, as the following example shows.

\begin{example}
\label{exC:no_completion}
Let $H=\{h\}$, $T=\{1,2\}$, $\Theta=\RR$, and let $\DD$ be the set of all finite subsets of $\Theta$. Given $Y\subseteq X_h^D$, let $C_h(Y)$ be the set of
term-2 contracts in $Y$ if some doctor's only contract in $Y$ has term 2, and the set of term-1 contracts in $Y$ otherwise. Each doctor has at most one
contract of each term, so $C_h(Y)$ is feasible.

\emph{Density.} Replacing a doctor preserves the contractual terms available to each doctor. Hence, for every $D\in\DD$, $d\in D$,
$d'\in\Theta\setminus D$, and feasible $Y\subseteq X_h^D$, $C_h(Y_{d\to d'})=C_h(Y)_{d\to d'}$. Since every finite population is admissible, $D\cup\{d'\}\in\DD$. Thus $C_h$ is dense.

\emph{IRC.} Let $y\in Y\setminus C_h(Y)$. If some doctor's only contract in $Y$ has term 2, then $y$ has term 1, and removing it leaves such a doctor and the
term-2 contracts unchanged. Otherwise, $y$ is the term-2 contract of a doctor who also has a term-1 contract in $Y$, and removing it creates no doctor whose
only contract has term 2 and leaves the term-1 contracts unchanged. In both cases, $C_h(Y\setminus\{y\})=C_h(Y)$.

\emph{Weak substitutes.} On a feasible set $Y$, $C_h$ chooses all term-2 contracts if $Y$ contains one, and all contracts otherwise. If $x\in C_h(Y)$ and
$y\in Y\setminus\{x\}$, then $x$ remains chosen from $Y\setminus\{y\}$ in either case.

\emph{No substitutable completion.} Let $a,b$ be distinct doctors, and write $a_t=(a,h,t)$ and $b_t=(b,h,t)$. Then
\[
C_h(\{a_1,b_2\})=\{b_2\},\qquad C_h(\{a_2,b_1\})=\{a_2\},\qquad C_h(\{a_1,a_2,b_1,b_2\})=\{a_1,b_1\}.
\]
If $\widehat C$ were a completion of $C_h$ satisfying substitutes, then, since $\widehat C$ agrees with $C_h$ on feasible sets (every subset of a feasible set is feasible), $a_1\notin\widehat C(\{a_1,b_2\})$ and $b_1\notin\widehat C(\{a_2,b_1\})$, so by substitutes $a_1,b_1\notin\widehat C(\{a_1,a_2,b_1,b_2\})$. Then $\widehat C(\{a_1,a_2,b_1,b_2\})\subseteq\{a_2,b_2\}$ is feasible, and a completion would have to equal
$C_h(\{a_1,a_2,b_1,b_2\})=\{a_1,b_1\}$, a contradiction.
\end{example}

\begin{definition}
\label{defC:dense_pref_exists}
The structure $(\Theta,\DD,T)$ \textbf{admits a dense preference relation} if there exists a dense preference relation on $\XX_h$ for some hospital $h$.
\end{definition}

This is a condition on the type space and the admissible populations, not on the hospitals' actual primitives. It is mild: it holds, for instance, whenever types can be linearly ordered (e.g., by a real-valued score) so that any doctor in an admissible population can be replaced by an admissible new type occupying the same position in that order. This is the case in all of our examples.

\begin{theoremC}
\label{thmC:necessity_stability}
Suppose $(\Theta,\DD,T)$ admits a dense preference relation and $|H|\geq 2$. If some hospital $h$ has a dense choice rule satisfying IRC that violates weak
substitutes, then there exist dense, unit-demand preferences for every other hospital, an admissible population $D\in\DD$, and a profile of doctor
preferences $\bm R$ such that the market $(D,\bm R)$ has no stable outcome.
\end{theoremC}

\begin{proof}
The proof of Theorem~\ref{thm:necessity_stability} uses $h$ only through its choices and IRC, except that it applies Lemma~\ref{lem:auxiliary_preferences}
to $\succ_h$. Applying Lemma~\ref{lem:auxiliary_preferences} instead to a dense preference relation constructed for hospital $h$, which exists by assumption,
the same proof applies verbatim.\end{proof}

\subsection{Revisiting Theorems \ref{thm:characterization_stable_strategy_proof_richness} and \ref{thm:necessity_stable_strategy_proof}}

\begin{theoremC}
\label{thmC:sp}
Let $(\Theta,\DD,H,T,(C_h)_{h\in H})$ be an environment with choice rules in which each $C_h$ is dense and satisfies IRC, weak substitutes, and weak size
monotonicity. Then a stable and strategy-proof mechanism exists. Moreover, the DA mechanism coincides with the CO mechanism, is the unique stable and
strategy-proof mechanism, and is group strategy-proof.
\end{theoremC}

\begin{proof}
The proof of Theorem~\ref{thm:characterization_stable_strategy_proof_richness} uses preferences only to establish agreement with the original choice rule on feasible menus in Lemma~\ref{lem:single_embedding}, through Claim~2 in the proof of Theorem~\ref{thm:characterization_stable_richness}, and in appealing to Theorem~\ref{thm:characterization_stable_richness} and its proof for stability, the coincidence of DA and CO, and observable substitutes. Construct the doctors in $K(d)$ as in the proof of Theorem~\ref{thmC:stability}. Since the restriction of an embedding to a feasible menu is a simultaneous replacement of doctors of the kind considered in that proof, Claim~2 follows from the replacement property established there for feasible menus, and Theorem~\ref{thmC:stability} replaces Theorem~\ref{thm:characterization_stable_richness}. All remaining steps, namely the appeal to \citet[Theorem~5]{ravi_isomorphism}, which is stated for choice rules, for group strategy-proofness and hence strategy-proofness, and to \citet[Theorem~1b]{hatfield_et_al_2021} for uniqueness, use only choices and IRC.
\end{proof}

\begin{theoremC}
\label{thmC:necessity_sp}
Suppose $(\Theta,\DD,T)$ admits a dense preference relation, $|H|\geq 2$, and $|T|>1$. If some hospital $h$ has a dense choice rule satisfying IRC that violates
weak substitutes or weak size monotonicity, then there exist dense, unit-demand preferences for every other hospital such that no stable and strategy-proof
mechanism exists.
\end{theoremC}

\begin{proof}
If $C_h$ violates weak substitutes, apply Theorem~\ref{thmC:necessity_stability}. Otherwise, Theorem~\ref{thmC:stability} shows that $C_h$ satisfies
observable substitutes, and the proof of Theorem~\ref{thm:necessity_stable_strategy_proof} applies verbatim, with the auxiliary hospitals constructed by Lemma~\ref{lem:auxiliary_preferences} from a dense preference relation constructed for hospital $h$, which exists by assumption.
\end{proof}

%%%%%%%%
%%%%%%%% ADDITIONAL REMARKS
%%%%%%%%
\section{Additional Remarks}
\label{appendix:remarks}

\subsection{Revisiting the \citet{hatfield_et_al_2021} example}
\label{sec:hatfield_et_al_example}

We revisit Example~4 of \citet{hatfield_et_al_2021}, which they use to establish the necessity of non-manipulability via contractual terms for the existence of a stable and strategy-proof mechanism. Our characterization does not require this condition. Theorem~\ref{thm:characterization_stable_strategy_proof_richness} implies that the preferences in their example cannot be extended to dense preferences satisfying weak substitutes and weak size monotonicity. We illustrate why by examining their example directly.

Consider a population $D=\{d,e\}$ of two doctors and a hospital $h$. Let $x,\hat x$ be two contracts involving $d$ and $h$, and let $y,\hat y$ be two contracts involving $e$ and $h$. The preferences of $h$ over feasible sets of these contracts are
\[
\{\hat y\}\succ_h\{\hat x\}\succ_h\{x,y\}\succ_h\{x\}\succ_h\{y\}\succ_h\varnothing,
\]
with all other feasible sets unacceptable. As shown by \citet{hatfield_et_al_2021}, the induced choice rule satisfies observable substitutes and observable size monotonicity, yet no stable and strategy-proof mechanism exists for this fixed-population environment.

Suppose, towards a contradiction, that these preferences are the restriction to $D$ of a preference relation $\succ_h$ that is dense and satisfies weak substitutes and weak size monotonicity across admissible populations. By density, there exists a doctor $a$ similar to $d$ relative to $D$, and a doctor $b$ similar to $e$ relative to $D\cup\{a\}$. Let $w$ and $\hat w$ be obtained from $x$ and $\hat x$, respectively, by replacing $d$ with $a$, and let $z$ and $\hat z$ be obtained from $y$ and $\hat y$, respectively, by replacing $e$ with $b$. The menu $\{x,y,\hat w,\hat z\}$ is feasible, since it involves four distinct doctors.

Since $C_h(\{\hat x,y\})=\{\hat x\}$, Lemma~\ref{lem:replacement} implies $C_h(\{\hat w,y\})=\{\hat w\}$. By weak substitutes, $y\notin C_h(\{x,y,\hat w,\hat z\})$. Similarly, $C_h(\{\hat y,x\})=\{\hat y\}$ implies $C_h(\{\hat z,x\})=\{\hat z\}$, and therefore weak substitutes implies $x\notin C_h(\{x,y,\hat w,\hat z\})$. Since neither $x$ nor $y$ is chosen, IRC implies $C_h(\{x,y,\hat w,\hat z\})=C_h(\{\hat w,\hat z\}).$ Moreover, $C_h(\{\hat x,\hat y\})=\{\hat y\}$, so successive replacements of $d$ with $a$ and $e$ with $b$, using Lemma~\ref{lem:replacement}, give $C_h(\{\hat w,\hat z\})=\{\hat z\}$. Hence, $C_h(\{x,y,\hat w,\hat z\})=\{\hat z\}.$ But this violates weak size monotonicity, since $\{x,y\}\subseteq\{x,y,\hat w,\hat z\}$ are both feasible and $C_h(\{x,y\})=\{x,y\}$. Thus, the original preferences cannot be extended to dense preferences satisfying weak substitutes and weak size monotonicity. 

\subsection{Substitutable completions and size monotonicity}
\label{sec:no_size_monotone_completion}

Consider an instance of Example~\ref{ex:priority_staffing} in which each department has capacity one. Fix a population consisting of a senior doctor and a junior doctor, with the senior doctor having the higher qualification score. Among arrangements involving the junior doctor alone, the hospital prefers her morning contract in the first department to her evening contract there. Among arrangements involving both doctors, with the senior doctor working in the second department in the evening, it prefers the junior doctor to work in the first department in the evening rather than in the morning. Complete the remaining comparisons between arrangements involving the same team, and between unacceptable arrangements, in a rank-based manner.

Consider the senior and junior doctors in the example. Denote by $a_1$ and $a_2$ the senior doctor's morning contract in the first department and evening contract in the second department, respectively, and by $b_1$ and $b_2$ the junior doctor's morning and evening contracts in the first department, respectively. Writing $C$ for the hospital's choice rule, we have
\[
C(\{b_1,b_2\})=\{b_1\},\qquad
C(\{a_2,b_1,b_2\})=\{a_2,b_2\},
\]
and
\[
C(\{a_1,b_i\})=\{a_1\}\qquad (i=1,2).
\]

Suppose $\widehat C$ is a substitutable completion of $C$. From $\{a_2,b_1,b_2\}$, it must either choose $\{a_2,b_2\}$ or an infeasible set containing both $b_1$ and $b_2$. In either case, substitutes implies that $b_2\in\widehat C(\{b_1,b_2\})$. By the definition of a completion, this requires $\widehat C(\{b_1,b_2\})=\{b_1,b_2\}$.

Since $\{a_1,b_i\}$ is feasible, $\widehat C(\{a_1,b_i\})=\{a_1\}$ for $i=1,2$. By substitutes, neither $b_1$ nor $b_2$ belongs to $\widehat C(\{a_1,b_1,b_2\})$. Consequently, this choice is feasible and, by the definition of a completion, equals $\{a_1\}$. Thus,
\[
|\widehat C(\{a_1,b_1,b_2\})|
=1<2
=|\widehat C(\{b_1,b_2\})|,
\]
violating size monotonicity.

\subsection{Under density, weak substitutes does not imply bilateral substitutes}\label{sec:bilateral_example}

The preferences of hospital $h$ satisfy {\bf bilateral substitutes} \citep{hatkoj10} if for each
$D\in\mathcal D$, each $Y\subseteq X_h^D$, and any two distinct contracts
$x,y\in X_h^D\setminus Y$ such that $\mathsf{d}(x), \mathsf{d}(y)\notin \mathsf{d}(Y)$,
\[
y\notin C_h(Y\cup\{y\})
\quad\Longrightarrow\quad
y\notin C_h(Y\cup\{x,y\}).
\]

We show that even when preferences are dense, weak substitutes remains a weaker property than bilateral substitutes. Let $\Theta=\mathbb R$,
where each doctor is characterized by a skill level, and let $\mathcal D$ be the set of all finite subsets of $\Theta$. There is one hospital and
three contractual terms, $K$, $C$, and $R$. We suppress the hospital from the notation and write each contract as a doctor--term pair.

The \emph{composition} of a feasible set records how many of its contracts have each term. The hospital ranks feasible sets first by composition,
\[
KC \succ CRR \succ K \succ CR \succ RR \succ C \succ R \succ \varnothing,
\]
where, for example, $KC$ denotes a pair consisting of one $K$-contract and one $C$-contract, and all other compositions are unacceptable, ranked below
$\varnothing$ by the number of $K$-contracts, then of $C$-contracts, then of $R$-contracts, more being better. Sets with the same composition are ranked
by listing the doctors' skill levels in decreasing order under $K$, then under $C$, and then under $R$, and comparing these lists lexicographically,
preferring the higher skill level at the first difference. Since distinct doctors have distinct skill levels, this defines a linear order on the feasible
subsets of $X_h^D$ for every $D\in\DD$.

\emph{Density.} Fix $D\in\mathcal D$ and $d\in D$, and choose $d'\notin D$ whose skill level has the same position as $d$'s relative to every other doctor
in $D$; such a $d'$ exists because $D$ is finite. Replacing $d$ by $d'$ in all of her contracts preserves the composition of every feasible set and every
comparison of skill levels. Since the ranking of feasible sets depends only on these, $d'$ is similar to $d$ relative to $D$.

\emph{Weak substitutes.} Let $Y$ be a feasible set of contracts. The ranking of compositions implies that $C_h(Y)$ is as follows:
(i) if $Y$ contains both $K$- and $C$-contracts, the highest-skill contract of each of these terms, which involve different doctors since $Y$ is feasible;
(ii) if $Y$ contains $K$- but no $C$-contracts, the highest-skill $K$-contract;
(iii) if $Y$ contains no $K$-contract, the highest-skill $C$-contract, if any, together with the two highest-skill $R$-contracts, or all $R$-contracts if
there are fewer than two.
Now take distinct $x,y\in Y$ with $x\in C_h(Y)$. If $Y$ and $Y\setminus\{y\}$ fall under the same case, $x$ remains chosen, since a contract that is among
the highest-skill contracts of its term remains so when another contract is removed. Otherwise $y$ is the only contract of its term: removing the only
$K$-contract in case (i) leads to case (iii), where the chosen $C$-contract remains chosen; removing the only $C$-contract in case (i) leads to case (ii),
where the chosen $K$-contract remains chosen; and removing the only $K$-contract in case (ii) is impossible, since that contract is the only chosen one and
$x\neq y$. Hence $x\in C_h(Y\setminus\{y\})$.

\emph{Bilateral substitutes fails.} Pick distinct doctors $a,b,c$, and let $x=(a,R)$, $y=(b,R)$, $z=(c,C)$, and $\widehat z=(c,K)$, and let $Y=\{z,\widehat z\}$.
Since $z$ and $\widehat z$ involve the same doctor, no feasible subset of $Y\cup\{x,y\}$ has composition $KC$. Each feasible subset of $Y\cup\{y\}$ has a
composition ranked no higher than $K$, and $\{\widehat z\}$ has composition $K$, so $C_h(Y\cup\{y\})=\{\widehat z\}$. After $x$ is added, the feasible set
$\{x,y,z\}$ of composition $CRR$ becomes available, so $C_h(Y\cup\{x,y\})=\{x,y,z\}$. Thus adding $x$ makes $y$ chosen, even though
$\mathsf{d}(x),\mathsf{d}(y)\notin\mathsf{d}(Y)$, violating bilateral substitutes.

\subsection{Structural Properties}
\label{app:structure}

Under substitutes, the set of stable outcomes forms a lattice with a doctor-optimal stable outcome; under size monotonicity in addition, the rural hospitals theorem holds: each hospital signs the same number of contracts at every stable outcome, and every doctor who is matched at one stable outcome is matched at every stable outcome \citep{hatfi04}. This structure is already lost under weaker conditions studied in the fixed-population literature: for example, under bilateral substitutes, a doctor-optimal stable outcome need not exist \citep{hatkoj10}. The same is true under density, even when both weak substitutes and weak size monotonicity hold.

To see this, consider the college in Example~\ref{ex:terms_first}, modified so that it considers unfunded contracts first: from any menu, it first selects the unfunded contract of the highest-priority student, if any, then the funded contract of the highest-priority eligible student not already selected, if any, and finally fills any remaining position with unfunded contracts of students not already selected, in order of priority.\footnote{This example is similar to the Sherlock-Watson example in \citet{hidden}.} This choice rule is induced by preferences that rank acceptable sets lexicographically, first by the priority of the highest-priority unfunded student, then by the priority of the funded student, and finally by the priority of the second-highest-priority unfunded student, with the absence of a student ranked lowest in each comparison.\footnote{A feasible set is acceptable if it contains at most two students, at most one of whom is funded, and any funded student is eligible for funding. All other feasible sets are ranked below the empty set and ordered according to students' relative priorities and contractual terms in a rank-based manner.} These preferences are rank-based, and hence dense. On feasible menus, they induce the same choices as the original rule and therefore satisfy weak substitutes and weak size monotonicity.

We suppress the college coordinate in the notation for contracts. Let there be two eligible students, $d_1$ and $d_2$, where $d_1$ has higher priority. Student $d_1$ finds both positions acceptable and prefers the funded position to the unfunded one; $d_2$ accepts only the funded position. Then $\{(d_1,f)\}$ and $\{(d_1,u),(d_2,f)\}$ are both stable. In particular, $(d_1,f)$ does not block the second outcome: from $\{(d_1,f),(d_1,u),(d_2,f)\}$, the college admits $d_1$ to an unfunded position and $d_2$ to the funded position.\footnote{The order in which the college considers the two terms matters only for menus in which a student offers both. Under the original choice rule in Example~\ref{ex:terms_first}, the college would admit $d_1$ to the funded position from this menu and leave the second position empty, so only $\{(d_1,f)\}$ would be stable.} Student $d_1$ prefers the first outcome and $d_2$ the second; the college fills different numbers of positions at the two; and $d_2$ is matched at only one of them.

Thus, even under density, weak substitutes and weak size monotonicity guarantee neither a doctor-optimal stable outcome, nor a lattice structure, nor the rural hospitals theorem. Nevertheless, by Theorem~\ref{thm:characterization_stable_strategy_proof_richness}, the DA mechanism is the unique stable and strategy-proof mechanism.

\end{appendices}

\bibliographystyle{chicago}
\bibliography{matching}

\end{document}